\documentclass[journal,comsoc]{IEEEtran}

\usepackage[T1]{fontenc}
\usepackage{mathtools,amssymb,amsfonts}
\usepackage{bm}
\usepackage{cite}
\usepackage{graphicx}
\usepackage{booktabs}
\usepackage{microtype}
\usepackage{xcolor}
\usepackage{hyperref}
\hypersetup{hidelinks}
\usepackage{enumitem}
\usepackage{array}
\usepackage{placeins}

\newtheorem{lemma}{Lemma}
\newtheorem{theorem}{Theorem}
\newtheorem{corollary}{Corollary}
\newtheorem{proposition}{Proposition}

\title{Joint Finite-Power Feasibility for RSMA-Enabled ISAC with Imperfect Cancellation and Signal-Dependent Clutter}
\author{Surya~Harsha and Shankar~Prakriya%
\thanks{The authors are with the Department of Electrical Engineering, Indian Institute of Technology Delhi, New Delhi, India (e-mail: eez248398@iitd.ac.in; shankar@ee.iitd.ac.in).}}

\begin{document}
\bstctlcite{TWCReferenceControl}
\maketitle
\begin{abstract}
We characterize finite-power joint reliability in Rate-Splitting Multiple Access (RSMA)-enabled Integrated Sensing and Communications (ISAC) under imperfect Successive Interference Cancellation (SIC) and signal-dependent clutter. Unlike fixed-budget optimization, we ask whether both reliability targets are attainable, with sensing evaluated over a finite Coherent Processing Interval (CPI). Full RSMA decoding requires a user's private-stream received power to be large enough for private decoding but small enough for common decoding. This yields a necessary residual-SIC rate condition independent of power and beamforming. We derive the exact fixed-power-split critical power and worst-user high-power outage floor under channel uncertainty. On the sensing side, signal-dependent clutter yields two distinct behaviors at high power: detection probability saturates below one or approaches one depending on whether the target return contains a component unaffected by clutter. We derive each block's sensing critical power and the high-power sensing-outage floor under random signaling, with detection thresholds set by waveform rank. Combining both analyses, we distinguish when a dedicated sensing stream is needed only to meet a finite power budget from when communication streams alone cannot meet joint reliability targets at any finite power. We establish sufficient target--clutter spatial conditions under which adding the dedicated stream makes joint reliability feasible.
\end{abstract}


\section{Introduction}

Integrated Sensing and Communications (ISAC) enables a wireless system to deliver information to users while using the same transmitted signal to sense its surroundings. Early studies established the foundations of dual-function radar--communication signaling \cite{SturmWiesbeck2011,Hassanien2019}, while subsequent work developed the principles and applications of integrated sensing and communication networks \cite{Liu2020RoadAhead,Zhang2021Overview,Liu2022TowardISAC}. In multiuser systems, however, the transmitted beams must satisfy competing requirements. Their directions and powers determine the desired signals and interference at communication receivers while also controlling target illumination at the sensing receiver. Achieving both functions therefore requires managing the interaction between communication interference and sensing performance.

Rate-Splitting Multiple Access (RSMA) provides a flexible approach to managing multiuser interference. A multiantenna transmitter superposes a common stream decoded by all scheduled users and user-specific private streams, allowing part of the interference to be decoded and the remainder treated as noise \cite{Mao2018Bridge,Mao2022RSMASurvey}. This approach has demonstrated robustness to imperfect Channel State Information at the Transmitter (CSIT) \cite{Joudeh2016Robust,Joudeh2016SumRate}, making it particularly attractive for multiuser ISAC. In an RSMA--ISAC system, the common and private streams are transmitted through spatial beams that serve the users while simultaneously illuminating the sensing target. A sensing receiver observes the target return, and the transmitter may additionally radiate a dedicated sensing stream to provide another independently steerable beam. The resulting architecture offers several ways to balance user communication and target sensing.

The interplay between RSMA and ISAC was investigated in \cite{Yin2022RSMA6GPartII}, followed by studies of cooperative sensing and communication tradeoffs \cite{Gao2023CooperativeRSMAISAC} and joint radar--communication precoder design under partial CSIT \cite{CernaLoli2022PartialCSIT}. Subsequent work has considered multiuser communication with multiple sensing targets \cite{Chen2024MultiTargetRSMA}, near-field ISAC \cite{Zhou2025FlexibleNearField}, and cell-free deployments \cite{Camana2025CellFreeISAC}. Of particular relevance to the transmission architecture, \cite{Xu2021RSMAJRC} studies an optional dedicated radar sequence alongside RSMA communication streams, while \cite{Liu2026ImperfectSICISAC} examines channel-estimation errors and imperfect Successive Interference Cancellation (SIC). These studies demonstrate the versatility of RSMA--ISAC and establish several approaches to improving its performance.

A central objective in ISAC design has been to optimize transmission waveforms, beamformers, and sensing--communication performance under a prescribed power budget \cite{Liu2018OptimalWaveform,Liu2020JointBeamforming,Ouyang2023MIFramework}. Such optimization is important, but it does not by itself answer a different question: \textbf{if the required communication and sensing performance cannot be achieved at a given power, can increasing the transmit power eventually make the system feasible?} This distinction matters because additional transmit power strengthens not only useful signals but potentially the interference and clutter that limit their reception. To our knowledge, existing work does not characterize the joint finite-power reliability feasibility of RSMA--ISAC under imperfect SIC and signal-dependent clutter.

On the communication side, the difficulty arises from the two decoding stages of RSMA. A user's private stream acts as interference while decoding the common stream but becomes the desired signal after SIC. Increasing its received power therefore helps private decoding while making common decoding more difficult. Meanwhile, imperfect SIC leaves residual common-stream interference during private decoding. Successful decoding at both stages, referred to here as full RSMA decoding, consequently requires the received power of a user's own private stream to satisfy both lower and upper bounds. Unlike the one-sided Signal-to-Interference-plus-Noise Ratio (SINR) requirements of classical power control \cite{Yates1995Framework,SchubertBoche2004SINR}, these coupled constraints can make the prescribed communication rates infeasible regardless of transmit power.

Sensing presents a different limitation. Radar waveform research has long recognized that clutter and interference can depend on the transmitted waveform \cite{Naghibi2010RobustClutter,Naghibi2011Clutter,Tang2015RelativeEntropy,Setlur2016SignalDependent,Yang2022MultispectralSDI}, and clutter-aware ISAC design has incorporated environmental clutter into joint sensing--communication optimization \cite{Luo2024ClutterISAC}. In the system considered here, the disturbance covariance depends on the transmit covariance. Increasing power can therefore strengthen the target return and the clutter simultaneously. If the target return is confined to clutter-affected spatial directions, its detection probability can saturate below one even as transmit power increases. In contrast, a target-return component unaffected by transmit-induced clutter can continue to improve detection performance. Moreover, sensing takes place over a finite Coherent Processing Interval (CPI), so detection performance also depends on the realized transmitted symbol block. Thus, communication and sensing can both exhibit high-power reliability limitations, although the underlying physical mechanisms are different.

These limitations bring the choice of signaling architecture into focus. When sensing relies only on the common and private communication streams, the transmitted beams must support user decoding as well as target illumination. A dedicated sensing stream provides an additional spatial direction that may improve target illumination under clutter, but its interference at communication receivers must also be managed. The importance of receiver-side cancellation has been recognized in clutter-aware ISAC design \cite{Liao2023IRSClutter}, while experimental RSMA--ISAC results have identified operating conditions where omitting a dedicated sensing signal is preferable \cite{Lyu2026RSMAExperimental}. Thus, adding a sensing stream is not necessarily beneficial; its value depends on whether the resulting sensing improvement can be obtained without compromising communication reliability.

We define and compare two RSMA transmission modes. Mode C uses the common and private communication streams for both user communication and target sensing, without a dedicated sensing stream. Mode H adds a dedicated sensing stream alongside the communication streams. The dedicated stream is structurally necessary if no \textcolor{black}{admissible} Mode-C design can meet both reliability targets at any finite power but an \textcolor{black}{admissible} Mode-H design can. Under a finite power budget, it is necessary if Mode C cannot meet the targets within that budget but Mode H can.

We evaluate worst-user full RSMA decoding outage under channel uncertainty and finite-CPI sensing-detection outage over random transmitted blocks. For each function, we characterize its finite-power feasibility and high-power reliability limits, then combine these results to determine joint feasibility across the two transmission modes. This analysis distinguishes designs that require a larger power budget from those that remain infeasible regardless of transmit power. Our preliminary work \cite{HarshaGlobecom2026}
characterized the feasible common-power interval
for common-stream-only sensing with ZF-RSMA under
imperfect CSIT and SIC. The present work extends
the communication analysis to general fixed beam
directions and power allocations, incorporates
finite-CPI sensing reliability under signal-dependent
clutter, and establishes conditions for the necessity
of a dedicated sensing stream \textcolor{black}{within the admissible signaling families}.

\noindent The principal contributions are:

\begin{enumerate}[leftmargin=*]

\item \textbf{Communication finite-power feasibility under imperfect SIC (Lemmas~\ref{lem:two_sided_interval} and~\ref{lem:sic_rate_condition}; Theorem~\ref{thm:communication_criticality}; Corollary~\ref{cor:comm_outage_floor}).} We establish a necessary rate condition for full RSMA decoding that is independent of transmit power and beamforming. For fixed beam directions, a power split, and a channel realization, we derive necessary and sufficient feasibility conditions and the exact critical power, including its divergence at the feasibility boundary. Under channel uncertainty, we characterize the worst-user high-power outage floor and its implications for finite-power communication reliability.

\item \textbf{Finite-power sensing reliability under signal-dependent clutter (Theorem~\ref{thm:sensing_critical_power}; Corollary~\ref{cor:sensing_outage_floor}; Proposition~\ref{prop:sensing_covariance_mean_ncp}).} We characterize the high-power sensing limits of the finite-CPI GLRT and derive the exact sensing critical power for each transmitted block. Accounting for random transmitted blocks then yields the high-power sensing-outage floor. We further show that the covariance-level Noncentrality Parameter (NCP) equals the conditional mean of the block NCP, providing a tractable metric for pre-transmission analysis and \textcolor{black}{sufficient} feasibility \textcolor{black}{conditions}.

\item \textbf{Joint reliability and sensing-stream necessity (Corollary~\ref{cor:fixed_design_joint_power}; Theorem~\ref{thm:joint_criticality}; Proposition~\ref{prop:structural_certificate}; Corollary~\ref{cor:budget_structural_necessity}).} For a fixed design, we show that the joint critical power is the larger of the communication and sensing critical powers. Across transmission designs, we characterize joint feasibility using the high-power sensing success probability among communication-feasible designs. We further establish sufficient target--clutter conditions under which adding a dedicated sensing stream restores finite-power feasibility, together with a criterion for its necessity under a fixed power budget.

\end{enumerate}

For scalable numerical evaluation, Proposition~\ref{prop:rzf_private_layer} derives deterministic equivalents for the high-dimensional Regularized Zero-Forcing (RZF) private layer.

\emph{Notation:} Bold lowercase and uppercase symbols denote vectors and matrices, respectively. The operators $(\cdot)^T$, $(\cdot)^H$, \textcolor{black}{$(\cdot)^*$,} $(\cdot)^\dagger$, $\operatorname{tr}(\cdot)$, $\operatorname{rank}(\cdot)$, $\operatorname{range}(\cdot)$, and $\ker(\cdot)$ denote transpose, Hermitian transpose, \textcolor{black}{complex conjugation,} Moore--Penrose pseudoinverse, trace, rank, range, and null space. \textcolor{black}{$\operatorname{diag}(\cdot)$ constructs a diagonal matrix, and $|\mathcal S|$ denotes set cardinality.} We use $\|\cdot\|$ for the Euclidean \textcolor{black}{norm of vectors and spectral norm of matrices,} and $\|\cdot\|_F$ for the Frobenius \textcolor{black}{norm.} The symbols $\mathbf I_n$, $\mathbf0_n$, and $\mathbf1_n$ denote identity, all-zero, and all-one objects of indicated size. The symbols $\mathbb E$\textcolor{black}{,} $\Pr$\textcolor{black}{, $\operatorname{Cov}$, and $\operatorname{Var}$} denote expectation\textcolor{black}{,} probability\textcolor{black}{, covariance, and variance, respectively. The notation} $\mathcal{CN}(\mathbf m,\mathbf R)$ denotes a proper complex Gaussian law, and $\mathbf\Pi_{\mathcal S}$ denotes the orthogonal projector onto subspace $\mathcal S$. \textcolor{black}{For Hermitian matrices, $\mathbf A\preceq\mathbf B$ and $\mathbf A\prec\mathbf B$ indicate that $\mathbf B-\mathbf A$ is positive semidefinite and positive definite, respectively, with $\succeq$ and $\succ$ denoting the reverse inequalities.}\textcolor{black}{ Vector inequalities are componentwise}; $\xrightarrow{\rm a.s.}$ and $\overset{d}{=}$ denote almost-sure convergence and equality in distribution, respectively.

\section{System Model and Joint Feasibility Problem}
\label{sec:system_model}

\begin{figure}[h]
    \centering
    \includegraphics[width=\columnwidth]{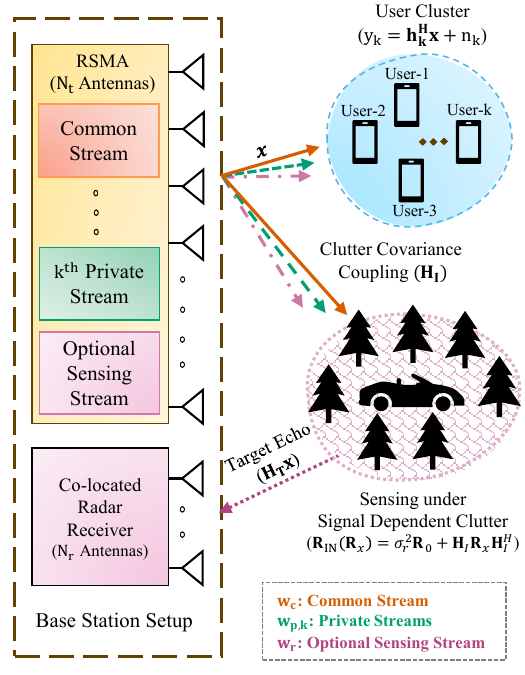}
    \caption{RSMA--ISAC system model with signal-dependent clutter. An $N_t$-antenna transmitter superposes one common stream, up to $K$ private streams, and an optional dedicated sensing stream to serve $K$ users and illuminate a scene observed by a co-located $N_r$-antenna sensing receiver. The target return is coherent \textcolor{black}{with} the transmitted waveform, while the disturbance covariance depends on the transmit covariance.}
    \label{fig:system_model}
\end{figure}

We consider the downlink RSMA--ISAC system illustrated in Fig.~\ref{fig:system_model}, where an $N_t$-antenna transmitter serves $K$ single-antenna users while a co-located $N_r$-antenna sensing receiver observes the target return. The users are indexed by $\mathcal K=\{1,\ldots,K\}$. Communication and sensing share the same time--frequency resource. The transmitter uses common and private communication streams to serve the users, with an optional dedicated sensing stream providing an additional beam for target illumination. The transmitted beams also generate signal-dependent clutter at the sensing receiver. We consider a CPI of $L$ snapshots, during which the beamformers, communication channels, and sensing scene remain fixed.

\subsection{Transmit and Communication Model}

The transmitter employs one-layer RSMA \cite{Mao2018Bridge,Mao2022RSMASurvey}, with the option of transmitting a dedicated sensing stream \cite{Xu2021RSMAJRC}. At snapshot $\ell$, let $s_c[\ell]$ denote the common-stream symbol, $s_{p,k}[\ell]$ the private-stream symbol intended for user $k$, and $s_r[\ell]$ the optional sensing-stream symbol. These symbols are mutually independent across streams and snapshots, with zero mean and unit average power. Let $\mathbf w_c$, $\mathbf w_{p,k}$, and $\mathbf w_r\in\mathbb C^{N_t}$ denote their respective unit-norm beamformers, with corresponding transmit powers $P_c$, $P_{p,k}$, and $P_r$. The transmitted vector $\mathbf x[\ell]\in\mathbb C^{N_t}$ is
\begin{equation}
\mathbf x[\ell]
=\sqrt{P_c}\mathbf w_c s_c[\ell]
+\sum_{k=1}^{K}\sqrt{P_{p,k}}\mathbf w_{p,k}s_{p,k}[\ell]
+\sqrt{P_r}\mathbf w_r s_r[\ell].
\label{eq:tx_signal}
\end{equation}
Mode C operates without the dedicated sensing stream ($P_r=0$), while Mode H \textcolor{black}{operates with a dedicated sensing stream ($P_r>0$)}.

Let $\mathbf h_k\in\mathbb C^{N_t}$ denote the downlink channel of user $k$, and let $n_k[\ell]\sim\mathcal{CN}(0,\sigma_n^2)$ denote its receiver noise, independent across users and snapshots. The \textcolor{black}{received signal sample} $y_k[\ell]$ \textcolor{black}{after matched filtering at user $k$} is
\begin{equation}
y_k[\ell]=\mathbf h_k^H\mathbf x[\ell]+n_k[\ell].
\label{eq:user_received_signal}
\end{equation}
The transmitter has an imperfect channel estimate $\widehat{\mathbf h}_k$. Let $\mathbf e_k$ denote a \textcolor{black}{zero-mean complex Gaussian} estimation-error component, independent of $\widehat{\mathbf h}_k$, \textcolor{black}{with covariance $\operatorname{Cov}(\mathbf e_k)=\tau_k^2\operatorname{Cov}(\widehat{\mathbf h}_k)$, where} $\tau_k\in[0,1]$ \textcolor{black}{characterizes} the CSIT uncertainty. The actual channel follows the Gauss--Markov model \cite{Wagner2012RZF}
\begin{equation}
\mathbf h_k=\sqrt{1-\tau_k^2}\,\widehat{\mathbf h}_k+\mathbf e_k.
\label{eq:gauss_markov_csit}
\end{equation}
\textcolor{black}{The covariance of $\widehat{\mathbf h}_k$ is independent of $\tau_k$, and consequently, $\operatorname{Cov}(\mathbf h_k)=\operatorname{Cov}(\widehat{\mathbf h}_k)$ for all $\tau_k\in[0,1]$.}

Each user first decodes the common stream while treating the private streams as interference. After SIC, a user with a private stream decodes its intended private \textcolor{black}{stream} in the presence of interference from other private streams and residual common-stream power. If a dedicated sensing stream is transmitted, it may also interfere with both decoding stages. We denote by $\rho_{c,k}\in[0,1]$ the fraction of common-stream power remaining after SIC and by $\rho_{r,k}\in[0,1]$ the fraction of sensing-stream interference \textcolor{black}{power} remaining after receiver-side cancellation. In both cases, zero denotes perfect cancellation and one denotes no cancellation.

Let $\gamma_{c,k}$ and $\gamma_{p,k}$ denote the SINRs for common- and private-stream decoding at user $k$, respectively. The common-stream SINR is
\begin{equation}
\gamma_{c,k}
=
\frac{P_c|\mathbf h_k^H\mathbf w_c|^2}
{\displaystyle
\sum_{j=1}^{K}P_{p,j}|\mathbf h_k^H\mathbf w_{p,j}|^2
+\rho_{r,k}P_r|\mathbf h_k^H\mathbf w_r|^2
+\sigma_n^2},
\label{eq:common_sinr}
\end{equation}
and the private-stream SINR after SIC is
\begin{equation}
\gamma_{p,k}=
\frac{P_{p,k}|\mathbf h_k^H\mathbf w_{p,k}|^2}
{\begin{aligned}
&\sum_{\substack{j=1\\j\ne k}}^{K}
P_{p,j}|\mathbf h_k^H\mathbf w_{p,j}|^2
+\rho_{r,k}P_r|\mathbf h_k^H\mathbf w_r|^2\\
&\quad+\rho_{c,k}P_c|\mathbf h_k^H\mathbf w_c|^2+\sigma_n^2
\end{aligned}}.
\label{eq:private_sinr}
\end{equation}

\subsection{Sensing Model with Signal-Dependent Clutter}
\label{subsec:sensing_model}

The transmitted signal also serves as the sensing waveform. Over $L$ snapshots, the transmitted vectors form the block $\mathbf X=[\mathbf x[1],\ldots,\mathbf x[L]]\in\mathbb C^{N_t\times L}$, which is known to the sensing receiver. Let $\mathbf H_T\in\mathbb C^{N_r\times N_t}$ denote the target-response matrix, which remains fixed over the CPI but is unknown to the sensing receiver. The disturbance block is denoted by $\mathbf N=[\mathbf n[1],\ldots,\mathbf n[L]]\in\mathbb C^{N_r\times L}$, where $\mathbf n[\ell]$ represents clutter and receiver disturbance at snapshot $\ell$. When the target is present, the received sensing block $\mathbf Y\in\mathbb C^{N_r\times L}$ is
\begin{equation}
\mathbf Y=\mathbf H_T\mathbf X+\mathbf N.
\label{eq:radar_observation}
\end{equation}

The target return is coherent \textcolor{black}{with} the transmitted waveform, whereas the clutter is modeled statistically through a covariance that depends on the transmitted signal. Let $\mathbf R_x$ denote the transmit covariance obtained by averaging over the transmitted symbols. Using their independence, zero mean, and unit average power \textcolor{black}{properties}, we obtain
\begin{equation}
\begin{aligned}
\mathbf R_x
&=\mathbb E\{\mathbf x[\ell]\mathbf x^H[\ell]\}\\
&=P_c\mathbf w_c\mathbf w_c^H
+\sum_{k=1}^{K}P_{p,k}\mathbf w_{p,k}\mathbf w_{p,k}^H
+P_r\mathbf w_r\mathbf w_r^H.
\end{aligned}
\label{eq:physical_tx_covariance}
\end{equation}

The sensing disturbance consists of a signal-independent component and transmit-dependent clutter. Let $\sigma_r^2\mathbf R_0$ denote the signal-independent disturbance covariance, where $\sigma_r^2>0$ is a noise-power scale\textcolor{black}{,} and $\mathbf R_0\succ\mathbf0$ is its normalized spatial covariance. Let $\mathbf H_I\in\mathbb C^{N_r\times N_t}$ describe the coupling of transmitted spatial power into the clutter covariance. The resulting disturbance covariance $\mathbf R_{\mathrm{IN}}(\mathbf R_x)$ is
\begin{equation}
\mathbf R_{\mathrm{IN}}(\mathbf R_x)
=\sigma_r^2\mathbf R_0
+\mathbf H_I\mathbf R_x\mathbf H_I^H.
\label{eq:disturbance_covariance}
\end{equation}
Conditioned on the transmit covariance and known transmitted block, the disturbance vectors are independent across snapshots and follow $\mathbf n[\ell]\sim\mathcal{CN}(\mathbf0_{N_r},\mathbf R_{\mathrm{IN}}(\mathbf R_x))$. The covariance parameters are known to the sensing processor\textcolor{black}{,} and remain fixed over the CPI. In this model, $\mathbf H_I\mathbf R_x\mathbf H_I^H$ represents transmit-dependent disturbance covariance rather than an additional coherent return \cite{Naghibi2010RobustClutter,Naghibi2011Clutter}.

\subsection{Rate Requirements, Signaling Modes, and Joint Feasibility}
\label{subsec:design_space_modes}

The communication and sensing models share the same transmitted signal. To examine their performance as transmit power increases, we \textcolor{black}{express the power allocated to each stream as a fraction of} the total radiated power. Let $P>0$ denote the total transmit power, and let $\alpha_c$, $\alpha_r$, and $\beta_k$ denote the power fractions allocated to the common stream, dedicated sensing stream, and private stream of user $k$, respectively. With $\boldsymbol\beta=[\beta_1,\ldots,\beta_K]^T$, the allocation satisfies
\begin{equation}
\begin{aligned}
P_c&=\alpha_cP,\qquad
P_r=\alpha_rP,\qquad
P_{p,k}=\beta_kP,\\
\alpha_c&\geq0,\quad \alpha_r\geq0,\quad
\boldsymbol\beta\succeq\mathbf0,\quad
\alpha_c+\alpha_r+\sum_{k=1}^{K}\beta_k=1.
\end{aligned}
\label{eq:alpha_constraints}
\end{equation}

\textcolor{black}{We define the normalized transmission design as $\theta\triangleq(\alpha_c,\alpha_r,\boldsymbol\beta,\mathbf w_c,\mathbf w_{p,1},\ldots,\mathbf w_{p,K},\mathbf w_r)$, where the power fractions satisfy~\eqref{eq:alpha_constraints} and the beamformers have unit norm.} For fixed $\theta$, increasing $P$ scales the transmitted powers without changing their relative allocation or beam directions. Let $\mathbf R_x(\theta)$ denote the normalized transmit covariance. Using the covariance established in Section~II-B, we obtain
\begin{equation}
\begin{aligned}
\mathbf R_x(P,\theta)&=P\mathbf R_x(\theta),\quad \textcolor{black}{\text{with}}\\
\mathbf R_x(\theta)
&=\alpha_c\mathbf w_c\mathbf w_c^H
+\sum_{k=1}^{K}\beta_k\mathbf w_{p,k}\mathbf w_{p,k}^H
+\alpha_r\mathbf w_r\mathbf w_r^H,
\end{aligned}
\label{eq:tx_covariance}
\end{equation}
where $\operatorname{tr}(\mathbf R_x(\theta))=1$.

Beam directions are selected before transmission using the available channel estimates and nominal or estimated sensing-side spatial information. \textcolor{black}{Sensing performance} is evaluated \textcolor{black}{using the actual target-response matrix $\mathbf H_T$ and disturbance covariance parameters in~\eqref{eq:disturbance_covariance}, even when only nominal or estimated sensing-side information is available at the transmitter.} \textcolor{black}{Let $\Theta$ denote a prescribed admissible signaling family, comprising normalized transmission designs satisfying~\eqref{eq:alpha_constraints}, with unit-norm beamformers selected using the available pre-transmission information.}

For communication, let $r_k$ denote the target rate of user $k$ in \textcolor{black}{bits per channel use (bpcu)}, and let $\mathbf r=[r_1,\ldots,r_K]^T$ collect the user-rate requirements. Under RSMA, a portion $r_{c,k}^{\mathrm{sh}}$, with $0\leq r_{c,k}^{\mathrm{sh}}\leq r_k$, of user $k$'s message is carried by the common stream, while the remaining portion is assigned to its private stream. Let $r_c$ denote the aggregate common-stream rate and $r_{p,k}$ the private rate of user $k$. Thus,
\begin{equation}
r_c=\sum_{k=1}^{K}r_{c,k}^{\mathrm{sh}},
\qquad
r_{p,k}=r_k-r_{c,k}^{\mathrm{sh}}.
\label{eq:rate_split_relations}
\end{equation}
All users decode the common stream at rate $r_c$, while user $k$ additionally decodes its private stream when $r_{p,k}>0$. We collect the stream rates in $\mathbf r_{\mathrm{str}}=(r_c,r_{p,1},\ldots,r_{p,K})^T$.

We consider one-layer RSMA with $r_c>0$. A user may receive its entire rate through the common stream, in which case its private stream is omitted. This also permits the common-only allocation, where $r_{p,k}=0$ for every user. Consistency between the transmitted streams and their rate requirements is enforced through
\begin{equation}
r_c>0\ \Longleftrightarrow\ \alpha_c>0,
\qquad
r_{p,k}>0\ \Longleftrightarrow\ \beta_k>0.
\label{eq:stream_support_convention}
\end{equation}

The two transmission modes differ in one respect: Mode C uses communication streams alone for both functions, whereas Mode H adds a dedicated sensing stream. \textcolor{black}{The corresponding mode-specific signaling families are}
\begin{equation}
\begin{aligned}
\Theta_C&=\{\theta\in\Theta:\alpha_c>0,\ \alpha_r=0\},\\
\Theta_H&=\{\theta\in\Theta:\alpha_c>0,\ \alpha_r>0\},
\end{aligned}
\label{eq:signaling_modes}
\end{equation}
with the stream-rate support conditions imposed for the chosen rate allocation.

The objective is to satisfy both communication and sensing reliability requirements. Communication reliability is measured by the largest decoding-outage probability among the scheduled users, \textcolor{black}{with prescribed tolerance $\epsilon_u\in(0,1)$.} For sensing, each transmitted block must achieve a conditional detection probability of at least $P_D^{\min}$ under a false-alarm probability not exceeding $P_{\mathrm{FA}}^{\max}$. The probability that a randomly transmitted block fails this detection requirement must not exceed \textcolor{black}{the sensing-outage tolerance $\epsilon_s\in(0,1)$.}

Joint finite-power feasibility requires an admissible transmission design that satisfies both reliability requirements at some finite transmit power. We determine whether this is possible under Modes C and H and whether a dedicated sensing stream is necessary when the transmit power is additionally constrained by a hardware budget $P\leq P_{\max}$.
\section{Full-Decoding Communication Feasibility}
\label{sec:communication_feasibility}

Full RSMA decoding requires each user to decode the common stream and, when private data is assigned, its intended private stream after SIC. The two decoding stages are coupled because a user's private stream interferes with common decoding, while residual common-stream power interferes with private decoding.

Let $\mathcal K_p=\{k\in\mathcal K:r_{p,k}>0\}$ denote the \textcolor{black}{set of} users assigned private streams\textcolor{black}{, and $\mathcal K\setminus\mathcal K_p$ the set of users without private streams}. For the rates specified in Section~II-C, let $\gamma_c^{\rm th}$ and $\gamma_{p,k}^{\rm th}$ denote the common- and private-stream SINR thresholds, respectively:
\begin{equation}
\gamma_c^{\rm th}=2^{r_c}-1,\qquad
\gamma_{p,k}^{\rm th}=2^{r_{p,k}}-1,\quad k\in\mathcal K_p.
\end{equation}
Every user must meet the common-stream threshold, while the private-stream threshold applies only to users in $\mathcal K_p$. Let $\mathcal E_{{\rm comm},k}$ denote successful decoding at user $k$. Using the SINRs established in Section~II-A, this event is
\begin{equation}
\mathcal E_{{\rm comm},k}\triangleq
\begin{cases}
\{\gamma_{c,k}\geq\gamma_c^{\rm th},
\ \gamma_{p,k}\geq\gamma_{p,k}^{\rm th}\},
&k\in\mathcal K_p,\\
\{\gamma_{c,k}\geq\gamma_c^{\rm th}\},
&k\in\mathcal K\setminus\mathcal K_p.
\end{cases}
\label{eq:full_decoding_event}
\end{equation}

\subsection{Coupled Common- and Private-Decoding Constraints}

For a fixed channel realization and transmit powers, let $S_{c,k}$ and $S_{p,k}$ denote the common-stream and intended private-stream powers received by user $k$, respectively. Let $I_k$ denote the interference from other users' private streams and the uncancelled dedicated sensing stream. These quantities are
\begin{equation}
\begin{aligned}
S_{c,k}&=P_c|\mathbf h_k^H\mathbf w_c|^2,\\
S_{p,k}&=P_{p,k}|\mathbf h_k^H\mathbf w_{p,k}|^2,\\
I_k&=\sum_{j\ne k}P_{p,j}|\mathbf h_k^H\mathbf w_{p,j}|^2
+\rho_{r,k}P_r|\mathbf h_k^H\mathbf w_r|^2.
\end{aligned}
\label{eq:comm_received_powers}
\end{equation}
The common- and private-stream SINRs can consequently be written as
\begin{equation}
\gamma_{c,k}=\frac{S_{c,k}}{S_{p,k}+I_k+\sigma_n^2},
\qquad
\gamma_{p,k}=\frac{S_{p,k}}{I_k+\rho_{c,k}S_{c,k}+\sigma_n^2}.
\label{eq:comm_sinr_received_powers}
\end{equation}

For a user with a private stream, increasing $S_{p,k}$ improves private decoding but increases interference during common decoding. The two SINR requirements \textcolor{black}{thus} place opposing bounds on the same received power\textcolor{black}{, coupling power allocation and beamformer design}. Let $U_k$ denote the upper bound imposed by common decoding\textcolor{black}{,} and $L_k$ the lower bound required for private decoding. Rearranging the SINR inequalities gives
\begin{equation}
\begin{aligned}
\gamma_{c,k}\geq\gamma_c^{\rm th}
&\Longleftrightarrow S_{p,k}\leq U_k,\\
U_k&=\frac{S_{c,k}}{\gamma_c^{\rm th}}-I_k-\sigma_n^2,
\end{aligned}
\label{eq:common_decoding_upper_bound}
\end{equation}
and
\begin{equation}
\begin{aligned}
\gamma_{p,k}\geq\gamma_{p,k}^{\rm th}
&\Longleftrightarrow S_{p,k}\geq L_k,\\
L_k&=\gamma_{p,k}^{\rm th}
\left(I_k+\rho_{c,k}S_{c,k}+\sigma_n^2\right).
\end{aligned}
\label{eq:private_decoding_lower_bound}
\end{equation}

\begin{lemma}[Joint common/private decoding bounds]
\label{lem:two_sided_interval}
For every user $k\in\mathcal K_p$, full RSMA decoding succeeds if and only if
\begin{equation}
L_k\leq S_{p,k}\leq U_k.
\label{eq:two_sided_decoding_interval}
\end{equation}
\end{lemma}

\begin{IEEEproof}
The result follows directly from the two SINR inequalities above. The complete derivation is given in Appendix~A.
\renewcommand{\IEEEQED}{\textcolor{black}{\IEEEQEDopen}}
\end{IEEEproof}

The interval expresses the competing decoding requirements: the intended private-stream power must be sufficiently large for private decoding but sufficiently small to permit common decoding. For users without private streams, only the common-stream condition applies.

\subsection{Residual-SIC Rate Feasibility}

The two-sided decoding interval must be nonempty. For a user $k\in\mathcal K_p$, the condition $L_k\leq U_k$ requires
\begin{equation}
\left(\frac{1}{\gamma_c^{\rm th}}
-\rho_{c,k}\gamma_{p,k}^{\rm th}\right)S_{c,k}
\geq
(1+\gamma_{p,k}^{\rm th})(I_k+\sigma_n^2).
\label{eq:comm_interval_nonempty}
\end{equation}
Since the right-hand side is strictly positive, the coefficient multiplying $S_{c,k}$ must also be positive.

\begin{lemma}[Residual-SIC rate condition]
\label{lem:sic_rate_condition}
For every user $k\in\mathcal K_p$, full RSMA decoding at any finite transmit power requires
\begin{equation}
\rho_{c,k}\gamma_c^{\rm th}\gamma_{p,k}^{\rm th}<1,
\label{eq:sic_rate_product_condition}
\end{equation}
or, equivalently,
\begin{equation}
\rho_{c,k}(2^{r_c}-1)(2^{r_{p,k}}-1)<1.
\label{eq:sic_rate_condition}
\end{equation}
\end{lemma}

\begin{IEEEproof}
The strict condition follows from \eqref{eq:comm_interval_nonempty}, since $I_k+\sigma_n^2>0$ and $\gamma_c^{\rm th}>0$.
\renewcommand{\IEEEQED}{\textcolor{black}{\IEEEQEDopen}}
\end{IEEEproof}

For $\rho_{c,k}>0$, the condition can also be expressed as an upper bound on the common-stream rate:
\begin{equation}
r_c<
\log_2\left(1+
\frac{1}{\rho_{c,k}(2^{r_{p,k}}-1)}
\right).
\label{eq:sic_common_rate_bound}
\end{equation}

Thus, imperfect SIC restricts the common/private rate pairs that can be supported, independently of transmit power and beamforming. With perfect SIC, $\rho_{c,k}=0$, this restriction disappears. The condition is necessary but not sufficient, since the received powers must still satisfy the decoding bounds in Lemma~\ref{lem:two_sided_interval}.

\subsection{Fixed-Power-Split Feasibility and Critical Power}

The residual-SIC condition in Lemma~\ref{lem:sic_rate_condition} identifies rate pairs that cannot be supported regardless of transmit power or beamforming. Satisfying this condition, however, does not guarantee successful decoding for a particular channel realization and transmission design. We now determine the exact power required when the channel, beam directions, and normalized power allocation are fixed.

For user $k$, let $c_k$, $g_{kj}$, and $g_{r,k}$ denote the squared channel gains associated with the common beam, private beam of user $j$, and dedicated sensing beam, respectively:
\begin{equation}
c_k=|\mathbf h_k^H\mathbf w_c|^2,\qquad
g_{kj}=|\mathbf h_k^H\mathbf w_{p,j}|^2,\qquad
g_{r,k}=|\mathbf h_k^H\mathbf w_r|^2.
\label{eq:comm_channel_gains}
\end{equation}
Using the stream-power allocation in Section~II-C, the received powers defined in Section~III-A become
\begin{equation}
\begin{aligned}
S_{c,k}&=P\alpha_c c_k,\qquad
S_{p,k}=P\beta_k g_{kk},\\
I_k&=P\left(
\sum_{j\ne k}\beta_jg_{kj}
+\rho_{r,k}\alpha_r g_{r,k}
\right).
\end{aligned}
\label{eq:comm_received_powers_normalized}
\end{equation}

For users with private streams, successful decoding requires both bounds in Lemma~\ref{lem:two_sided_interval} to hold. We express these requirements through a lower-decoding margin $m_k^L=S_{p,k}-L_k$ and an upper-decoding margin $m_k^U=U_k-S_{p,k}$. A nonnegative margin means that the corresponding decoding requirement is satisfied. For a user without a private stream, only $m_k^U$ is required, since $S_{p,k}=0$ and the upper-bound condition reduces to common-stream decoding.

Substituting \eqref{eq:comm_received_powers_normalized} into these margins separates the total transmit power $P$ from the interference and beamforming coefficients. Let $a_k^L$ and $a_k^U$ denote the coefficients multiplying $P$ in the lower and upper decoding margins, respectively. For $k\in\mathcal K_p$,
\begin{equation}
\begin{aligned}
a_k^L
=\beta_kg_{kk}
-\gamma_{p,k}^{\rm th}\Bigg(
&\sum_{j\ne k}\beta_jg_{kj}
+\rho_{r,k}\alpha_r g_{r,k}\\
&+\rho_{c,k}\alpha_c c_k
\Bigg),
\end{aligned}
\label{eq:comm_lower_coefficient}
\end{equation}
while for every $k\in\mathcal K$,
\begin{equation}
a_k^U
=\frac{\alpha_c c_k}{\gamma_c^{\rm th}}
-\beta_kg_{kk}
-\sum_{j\ne k}\beta_jg_{kj}
-\rho_{r,k}\alpha_r g_{r,k}.
\label{eq:comm_upper_coefficient}
\end{equation}
The decoding margins consequently take the form
\begin{equation}
m_k^L=Pa_k^L-\gamma_{p,k}^{\rm th}\sigma_n^2,\quad k\in\mathcal K_p,
\label{eq:comm_lower_margin}
\end{equation}
\begin{equation}
m_k^U=Pa_k^U-\sigma_n^2,\quad k\in\mathcal K.
\label{eq:comm_upper_margin}
\end{equation}

These expressions determine whether increasing transmit power can satisfy the decoding requirements. Since $\sigma_n^2>0$ and the active private-stream thresholds are positive, a decoding margin can become nonnegative at finite power only when its corresponding coefficient is strictly positive.

\begin{theorem}[Fixed-power-split communication feasibility and critical power]
\label{thm:communication_criticality}
For a fixed channel realization, beam directions, stream-rate allocation, and normalized power split satisfying the stream-support conditions, full RSMA decoding is feasible at finite transmit power if and only if
\begin{equation}
a_k^L>0,\quad k\in\mathcal K_p,
\qquad
a_k^U>0,\quad k\in\mathcal K.
\label{eq:comm_feasibility_coefficients}
\end{equation}
When these conditions hold, the exact instantaneous communication critical power \textcolor{black}{$P_{\mathrm{crit,inst}}^{\rm comm}$} is
\begin{equation}
P_{\mathrm{crit,inst}}^{\rm comm}
=
\max\left\{
\max_{k\in\mathcal K_p}
\frac{\gamma_{p,k}^{\rm th}\sigma_n^2}{a_k^L},
\quad
\max_{k\in\mathcal K}
\frac{\sigma_n^2}{a_k^U}
\right\}.
\label{eq:comm_instantaneous_critical_power}
\end{equation}
The maximum over an empty private-stream set is taken as zero.
\end{theorem}

\begin{IEEEproof}
Equations~\eqref{eq:comm_lower_margin} and~\eqref{eq:comm_upper_margin} require each applicable coefficient to be positive. Under these conditions, their simultaneous satisfaction is equivalent to $P$ \textcolor{black}{meeting or} exceeding both sets of power thresholds. The full derivation is given in Appendix~A.
\renewcommand{\IEEEQED}{\textcolor{black}{\IEEEQEDopen}}
\end{IEEEproof}

The result distinguishes insufficient transmit power from an infeasible decoding configuration. When every required coefficient is positive, the critical power is finite and is determined by the most demanding decoding constraint. If any required coefficient is nonpositive, no finite power can satisfy all decoding requirements. Furthermore, the critical power diverges as any required positive coefficient approaches zero. Because the decoding inequalities are non-strict, the critical power itself is feasible.

\subsection{Operational Communication Feasibility}

Theorem~\ref{thm:communication_criticality} determines feasibility for a known channel realization. In practice, the transmitter selects its beams using imperfect CSIT, so the actual channels remain uncertain when the design is chosen. We therefore evaluate reliability over the channel uncertainty while keeping the pre-transmission design fixed.

Let $p_{{\rm out},k}^{\rm comm}(P,\theta)$ denote the probability that user $k$ fails full decoding at transmit power $P$. Let $p_{{\rm out},{\rm wu}}^{\rm comm}(P,\theta)$ denote the largest such probability among the scheduled users, which is our worst-user communication-outage measure. Using the success event defined in Section~III-A,
\begin{equation}
\begin{aligned}
p_{{\rm out},k}^{\rm comm}(P,\theta)
&=1-\Pr\{\mathcal E_{{\rm comm},k}(P,\theta)\},\\
p_{{\rm out},{\rm wu}}^{\rm comm}(P,\theta)
&=\max_{k\in\mathcal K}
p_{{\rm out},k}^{\rm comm}(P,\theta).
\end{aligned}
\label{eq:comm_outage_probabilities}
\end{equation}
The \textcolor{black}{communication} reliability requirement is $p_{{\rm out},{\rm wu}}^{\rm comm}(P,\theta)\leq\epsilon_u$.

The worst-user criterion bounds each user's outage probability individually. \textcolor{black}{In contrast,} the scheduled-set outage probability $p_{\rm out,sys}^{\rm comm}$ \textcolor{black}{is} the probability that at least one user fails \textcolor{black}{to decode successfully}. \textcolor{black}{Applying} the union bound \textcolor{black}{gives}
\begin{equation}
\begin{aligned}
p_{\rm out,sys}^{\rm comm}
&\textcolor{black}{\triangleq 1-\Pr\left\{\bigcap_{k\in\mathcal K}\mathcal E_{{\rm comm},k}\right\}}\\
&\leq\sum_{k\in\mathcal K}p_{{\rm out},k}^{\rm comm}
\leq Kp_{{\rm out},{\rm wu}}^{\rm comm}.
\end{aligned}
\label{eq:comm_system_union_bound}
\end{equation}
Thus, a worst-user target of $\epsilon_u=\epsilon_{\rm sys}/K$ is sufficient to guarantee a scheduled-set outage target $\epsilon_{\rm sys}$, without assuming independent user failures.

\textcolor{black}{The instantaneous critical power in~\eqref{eq:comm_instantaneous_critical_power} is realization-dependent and requires successful decoding by all users.} For a fixed normalized design $\theta$ and outage tolerance $\epsilon_u$, \textcolor{black}{we instead} define the operational communication critical power $P_{\mathrm{crit,wu}}^{\rm comm}(\theta;\epsilon_u)$ \textcolor{black}{through the worst-user outage probability as}
\begin{equation}
P_{\mathrm{crit,wu}}^{\rm comm}(\theta;\epsilon_u)
\triangleq
\inf\left\{
P>0:
p_{{\rm out},{\rm wu}}^{\rm comm}(P,\theta)
\leq\epsilon_u
\right\}.
\label{eq:comm_operational_critical_power}
\end{equation}
The critical power is assigned the value $+\infty$ when the set is empty.

To relate this quantity to the instantaneous feasibility conditions, let $T_k(\textcolor{black}{\theta})$ denote the \textcolor{black}{random} minimum \textcolor{black}{transmit} power required for successful decoding \textcolor{black}{at user $k$ under channel uncertainty}, conditioned on the available channel estimates. If the applicable feasibility coefficients are not strictly positive, we set $T_k=+\infty$. Otherwise, Theorem~\ref{thm:communication_criticality} gives
\begin{equation}
T_k(\textcolor{black}{\theta})=
\begin{cases}
\displaystyle
\max\left\{
\frac{\gamma_{p,k}^{\rm th}\sigma_n^2}{a_k^L},
\frac{\sigma_n^2}{a_k^U}
\right\},
&
\begin{gathered}
k\in\mathcal K_p,\\
a_k^L>0,\ a_k^U>0,
\end{gathered}
\\[2ex]
\displaystyle\frac{\sigma_n^2}{a_k^U},
&
\begin{gathered}
k\notin\mathcal K_p,\\
a_k^U>0,
\end{gathered}
\\[2ex]
+\infty,&\text{otherwise}.
\end{cases}
\label{eq:comm_user_required_power}
\end{equation}
\textcolor{black}{The randomness of $T_k(\theta)$ arises from the channel-dependent feasibility coefficients.} The user-level success event and outage probability satisfy
\begin{equation}
\begin{aligned}
\mathcal E_{{\rm comm},k}(P,\theta)
&\Longleftrightarrow T_k(\theta)\leq P,\\
p_{{\rm out},k}^{\rm comm}(P,\theta)
&=\Pr\{T_k(\theta)>P\}.
\end{aligned}
\label{eq:comm_required_power_tail}
\end{equation}

This representation shows that communication outage is the probability that a user requires more transmit power than is available. A realization with $T_k=+\infty$ cannot satisfy its decoding requirements at any finite power and therefore contributes to a persistent outage floor.

\textcolor{black}{Since the outage probability in~\eqref{eq:comm_required_power_tail} is nonincreasing in $P$ and bounded below by zero, its high-power limit exists.}
Let $p_{{\rm out},k}^{{\rm comm},\infty}(\theta)$ denote user $k$'s high-power outage floor, and let $p_{{\rm out},{\rm wu}}^{{\rm comm},\infty}(\theta)$ denote the corresponding worst-user floor. They are
\begin{equation}
\begin{aligned}
p_{{\rm out},k}^{{\rm comm},\infty}(\theta)
&\textcolor{black}{\triangleq\lim_{P\to\infty}p_{{\rm out},k}^{\rm comm}(P,\theta)}\\
&=\Pr\{T_k(\theta)=+\infty\},\\
p_{{\rm out},{\rm wu}}^{{\rm comm},\infty}(\theta)
&\textcolor{black}{\triangleq\lim_{P\to\infty}p_{{\rm out},{\rm wu}}^{\rm comm}(P,\theta)}\\
&=\max_{k\in\mathcal K}
p_{{\rm out},k}^{{\rm comm},\infty}(\theta).
\end{aligned}
\label{eq:comm_outage_floors}
\end{equation}

\begin{corollary}[High-power outage floor and operational critical power]
\label{cor:comm_outage_floor}
For every fixed normalized design $\theta$,
\begin{equation}
\begin{aligned}
p_{{\rm out},{\rm wu}}^{{\rm comm},\infty}(\theta)
<\epsilon_u
&\Longrightarrow
P_{\mathrm{crit,wu}}^{\rm comm}(\theta;\epsilon_u)<\infty,\\
p_{{\rm out},{\rm wu}}^{{\rm comm},\infty}(\theta)
>\epsilon_u
&\Longrightarrow
P_{\mathrm{crit,wu}}^{\rm comm}(\theta;\epsilon_u)=+\infty.
\end{aligned}
\label{eq:comm_floor_feasibility}
\end{equation}
\textcolor{black}{When} $p_{{\rm out},{\rm wu}}^{{\rm comm},\infty}(\theta)=\epsilon_u$,
\textcolor{black}{the outage floor must be attained at finite power rather than merely approached asymptotically. A} finite critical power exists if and only if there is a finite $P_0$ such that
\begin{equation}
\Pr\{P_0<T_k(\theta)<+\infty\}=0
\label{eq:comm_floor_boundary}
\end{equation}
for every user whose high-power outage floor equals $\epsilon_u$.
\end{corollary}

\begin{IEEEproof}
Since the events $\{T_k>P\}$ decrease to $\{T_k=+\infty\}$ as $P\to\infty$, continuity of probability from above gives the individual outage limits. Taking the maximum over finitely many users gives the worst-user limit. The strict feasibility implications follow from monotonicity of the outage probabilities. At equality, each user attaining the floor must have essentially bounded finite-valued required-power realizations, as expressed in \eqref{eq:comm_floor_boundary}.
\renewcommand{\IEEEQED}{\textcolor{black}{\IEEEQEDopen}}
\end{IEEEproof}

The corollary separates designs whose communication reliability improves sufficiently with power from those that retain an unacceptable outage floor. The floor is determined by channel realizations for which the fixed-design decoding requirements remain infeasible, regardless of the available transmit power.

\subsection{RZF Deterministic-Equivalent Outage Evaluator}
\label{subsec:rzf_de_evaluator}

\textcolor{black}{Regularized zero-forcing (RZF) precoding has been extensively studied for multiuser transmission~\cite{Peel2005RZF,Wagner2012RZF}, and large-system analysis has also been employed to characterize rate-splitting systems under imperfect CSIT~\cite{Dai2016RateSplitting}. For scalable outage evaluation, we use deterministic equivalents (DEs) for the desired signal and interuser interference powers of the RZF private layer, while retaining the random common- and sensing-beam gains. The latter need not exhibit the concentration of the private-layer power terms in the large-system regime.} The exact finite-power results established above remain independent of this evaluator.

The private beams are generated using the channel estimates available before transmission. Let $\widehat{\mathbf H}=[\widehat{\mathbf h}_1,\ldots,\widehat{\mathbf h}_K]\in\mathbb C^{N_t\times K}$ collect these estimates, and let $\eta>0$ be the RZF regularization parameter. For user $k$, the unnormalized RZF direction and its unit-norm beamformer are \cite{Wagner2012RZF}
\begin{equation}
\widetilde{\mathbf w}_{p,k}^{\rm RZF}(\eta)
=\left(\frac{1}{N_t}\widehat{\mathbf H}\widehat{\mathbf H}^{H}
+\eta\mathbf I_{N_t}\right)^{-1}\widehat{\mathbf h}_k,
\label{eq:rzf_unnormalized_beam}
\end{equation}
\begin{equation}
\mathbf w_{p,k}^{\rm RZF}(\eta)
=\frac{\widetilde{\mathbf w}_{p,k}^{\rm RZF}(\eta)}
{\|\widetilde{\mathbf w}_{p,k}^{\rm RZF}(\eta)\|},
\qquad k\in\mathcal K.
\label{eq:rzf_normalized_beam}
\end{equation}
The unit-norm beams approach zero-forcing (ZF) when $\eta\downarrow0$, $K<N_t$, \textcolor{black}{and $\operatorname{rank}(\widehat{\mathbf H})=K$}; as $\eta\to\infty$, they approach maximum-ratio transmission (MRT).

The common beam must serve the users while also contributing to target illumination. \textcolor{black}{To construct such a beam,} let $\mathcal I_{\rm sen}$ denote the nominal or estimated sensing-side spatial information available when the beams are chosen. The sensing-beam policy assigns each candidate unit-norm transmit direction $\mathbf v$ the score $\mathbf v^H\mathbf S_{\rm sen}(\mathcal I_{\rm sen})\mathbf v$, where $\mathbf S_{\rm sen}(\mathcal I_{\rm sen})\succeq\mathbf0$ is a policy-defined spatial score matrix. \textcolor{black}{For example, if $\mathcal I_{\rm sen}$ includes a nominal or estimated target-response matrix $\widehat{\mathbf H}_T$, one may choose $\mathbf S_{\rm sen}(\mathcal I_{\rm sen})=\widehat{\mathbf H}_T^H\widehat{\mathbf H}_T$ to favor target illumination.} Let $\mathbf u_{\rm sen}$ be a principal unit-norm eigenvector of this score matrix. Let $\mathbf u_{\rm com}$ be a unit-norm \textcolor{black}{communication-oriented} direction \textcolor{black}{determined} from $\widehat{\mathbf H}$. \textcolor{black}{For the numerical evaluation, we adopt the max--min beam-selection criterion described in Section~\ref{sec:numerical_results}.}

Let $\mu\in[0,1]$ control the mixing between the sensing-oriented and communication-oriented components. \textcolor{black}{Without changing their individual beamforming gains, we align the phase of $\mathbf u_{\rm com}$ with $\mathbf u_{\rm sen}$ so that $\mathbf u_{\rm sen}^H\mathbf u_{\rm com}$ is real and nonnegative, leaving its phase unchanged when the inner product is zero.} The resulting common beam is
\begin{equation}
\color{black}
\mathbf w_c(\mu)=
\frac{\sqrt{1-\mu}\,\mathbf u_{\rm sen}+\sqrt{\mu}\,\mathbf u_{\rm com}}
{\left\|\sqrt{1-\mu}\,\mathbf u_{\rm sen}+\sqrt{\mu}\,\mathbf u_{\rm com}\right\|}.
\label{eq:rzf_common_beam_mix}
\end{equation}

The endpoints $\mu=0$ and $\mu=1$ select sensing-oriented and communication-oriented common beams, respectively. Mode H \textcolor{black}{selects} $\mathbf w_r$ \textcolor{black}{separately from $\mathbf w_c$ using the available sensing information; for example, $\mathbf w_r=\mathbf u_{\rm sen}$ maximizes the same spatial score}.

\textcolor{black}{To obtain closed-form deterministic equivalents for the private-layer signal and interference powers, we adopt the following assumptions exclusively for the RZF outage evaluator.}

\noindent\textit{\textcolor{black}{Assumptions} (Large-system RZF evaluation regime):}
\begin{enumerate}[label=\textcolor{black}{\arabic*)},leftmargin=*]
\item
For this evaluator, every scheduled user is assigned a positive-rate private stream, $\mathcal K_p=\mathcal K$, and the total private-power fraction $1-\alpha_c-\alpha_r$ is strictly positive. \textcolor{black}{For analytical simplicity, the total private-stream power is apportioned equally among the $K$ users,} so that
\begin{equation}
\beta_{\textcolor{black}{k}}=\frac{1-\alpha_c-\alpha_r}{K},\qquad
P_{p,\textcolor{black}{k}}=\frac{(1-\alpha_c-\alpha_r)P}{K},
\quad \textcolor{black}{k}\in\mathcal K.
\label{eq:rzf_symmetric_private_power}
\end{equation}
\item The channel-estimate and estimation-error vectors specialize the model of Section~II-A to mutually independent, isotropic Gaussian vectors across users, with $\widehat{\mathbf h}_k\sim\mathcal{CN}(\mathbf0,\mathbf I_{N_t})$ and $\mathbf e_k\sim\mathcal{CN}(\mathbf0,\tau_k^2\mathbf I_{N_t})$, the estimate and error also being independent for each $k$.
\item The large-system sequence satisfies
\begin{equation}
N_t,K\longrightarrow\infty,\qquad
\frac{K}{N_t}\longrightarrow\ell_u\in(0,\infty).
\label{eq:rzf_large_system_load}
\end{equation}
Here $\ell_u$ is the asymptotic user-to-antenna load\textcolor{black}{, with $\ell_u>1$ corresponding to overloaded operation, which is accommodated by RZF for $\eta>0$}.
 \item \textcolor{black}{The total transmit power $P\in(0,\infty)$, power fractions $\alpha_c,\alpha_r$, and regularization parameter $\eta>0$ are held fixed as $N_t,K\to\infty$.}
\end{enumerate}

Let $P_p^{\rm tot}$ denote the power allocated to all private streams:
\begin{equation}
P_p^{\rm tot}\triangleq(1-\alpha_c-\alpha_r)P.
\label{eq:rzf_total_private_power}
\end{equation}
For the RZF matrix in \eqref{eq:rzf_unnormalized_beam}, let $\mathbf Q_\eta$ denote the resolvent and $m_{N_t}(\eta)$ its normalized trace:
\begin{equation}
\mathbf Q_\eta\triangleq
\left(\frac{1}{N_t}\widehat{\mathbf H}\widehat{\mathbf H}^H
+\eta\mathbf I_{N_t}\right)^{-1},\qquad
m_{N_t}(\eta)\triangleq\frac{1}{N_t}\operatorname{tr}(\mathbf Q_\eta).
\label{eq:rzf_resolvent}
\end{equation}
{\color{black}
\begin{lemma}[Large-system RZF gain and leakage]
\label{lem:rzf_gain_leakage}
Under the stated large-system assumptions, $m_{N_t}(\eta)$ converges almost surely to the positive solution of the fixed-point equation~\cite{Hachem2007DetEq,CouilletDebbah2011RMT,TulinoVerdu2004RMT}
{\color{black}
\begin{equation}
\begin{aligned}
m_\eta&=\left(\eta+\frac{\ell_u}{1+m_\eta}\right)^{-1}\\
&=\frac{\sqrt{(\eta+\ell_u-1)^2+4\eta}
-(\eta+\ell_u-1)}{2\eta}.
\end{aligned}
\label{eq:rzf_m_fixed_point}
\end{equation}
}
The corresponding negative derivative is
{\color{black}
\begin{equation}
q_\eta\triangleq-\frac{\partial m_\eta}{\partial\eta}
=\frac{m_\eta^2(1+m_\eta)^2}
{(1+m_\eta)^2-\ell_um_\eta^2},
\label{eq:rzf_q_eta}
\end{equation}
}
For each fixed user index $k$, the normalized intended gain and aggregate interuser leakage associated with the estimated channel satisfy
\begin{align*}
\frac{1}{N_t}|\widehat{\mathbf h}_k^H\mathbf w_{p,k}^{\rm RZF}|^2
&\xrightarrow{\rm a.s.}a_{\rm rzf}(\eta),\\
\frac{1}{N_t}\sum_{j\ne k}|\widehat{\mathbf h}_k^H\mathbf w_{p,j}^{\rm RZF}|^2
&\xrightarrow{\rm a.s.}b_{\rm rzf}(\eta),
\end{align*}
where
{\color{black}
\begin{equation}
a_{\rm rzf}(\eta)\triangleq\frac{m_\eta^2}{q_\eta},
\qquad
b_{\rm rzf}(\eta)\triangleq\frac{m_\eta}{q_\eta}-\eta.
\label{eq:rzf_gain_leakage_coefficients}
\end{equation}
}
\end{lemma}
\begin{IEEEproof}
The fixed-point relation follows from standard resolvent analysis~\cite{Hachem2007DetEq,CouilletDebbah2011RMT,TulinoVerdu2004RMT}, and~\eqref{eq:rzf_q_eta} follows by implicit differentiation. The gain and leakage limits follow from the leave-one-out resolvent and unit-norm beam normalization; see Appendix~\ref{app:rzf_proofs}.
\end{IEEEproof}
For $\ell_u<1$, the ZF limit $\eta\downarrow0$ yields $a_{\rm rzf}\to1-\ell_u$ and $b_{\rm rzf}\to0$, recovering the normalized ZF intended gain and vanishing estimated-channel interuser leakage.
}

\textcolor{black}{Incorporating CSIT uncertainty into the gain and leakage limits of Lemma~\ref{lem:rzf_gain_leakage}, we define the deterministic equivalents of the desired private-stream power $S_{p,k}^{\rm RZF}$ and interuser interference power $I_{p,k}^{\rm RZF}$ as}
\begin{equation}
S_{p,k}^{\rm RZF}\triangleq
\frac{P_p^{\rm tot}}{\ell_u}(1-\tau_k^2)a_{\rm rzf}(\eta),
\label{eq:rzf_desired_de}
\end{equation}
\begin{equation}
I_{p,k}^{\rm RZF}\triangleq
P_p^{\rm tot}\left[\tau_k^2+
\frac{1-\tau_k^2}{\ell_u}b_{\rm rzf}(\eta)\right].
\label{eq:rzf_private_interference_de}
\end{equation}
CSIT errors reduce intended gain and contribute to residual interuser interference.

\begin{proposition}[RZF deterministic equivalents for the private layer]
\label{prop:rzf_private_layer}
Under \textcolor{black}{the stated large-system assumptions}, \textcolor{black}{for each fixed user index $k$}, the RZF beamformers in \eqref{eq:rzf_normalized_beam} satisfy
\begin{equation}
P_{p,k}\bigl|\mathbf h_k^H\mathbf w_{p,k}^{\rm RZF}\bigr|^2
-S_{p,k}^{\rm RZF}\xrightarrow{\rm a.s.}0,
\label{eq:rzf_desired_convergence}
\end{equation}
and
\begin{equation}
\sum_{j\ne k}P_{p,j}
\bigl|\mathbf h_k^H\mathbf w_{p,j}^{\rm RZF}\bigr|^2
-I_{p,k}^{\rm RZF}\xrightarrow{\rm a.s.}0.
\label{eq:rzf_interference_convergence}
\end{equation}
\end{proposition}
\begin{IEEEproof}
The leave-one-out resolvent argument, including unit-norm beam normalization and the CSIT-error contribution, is given in \textcolor{black}{Appendix~\ref{app:rzf_proofs}}.
\renewcommand{\IEEEQED}{\textcolor{black}{\IEEEQEDopen}}
\end{IEEEproof}

{\color{black}
We use the private-layer power equivalents in Proposition~\ref{prop:rzf_private_layer} to approximate the decoding SINRs in~\eqref{eq:comm_sinr_received_powers}, retaining the random common and sensing gains $c_k$ and $g_{r,k}$. Let $V_k^{\rm RZF}$ denote the aggregate private-stream interference and noise power in common decoding, and $M_k^{\rm RZF}$ the remaining budget for residual common-stream and sensing-stream interference in private decoding. Since the private SINR requirement limits the total interference-plus-noise power to $S_{p,k}^{\rm RZF}/\gamma_{p,k}^{\rm th}$ under the DE approximation, we obtain
}

\begin{equation}
V_k^{\rm RZF}\triangleq
S_{p,k}^{\rm RZF}+I_{p,k}^{\rm RZF}+\sigma_n^2,
\label{eq:rzf_common_denominator_base}
\end{equation}
\begin{equation}
M_k^{\rm RZF}\triangleq
\frac{S_{p,k}^{\rm RZF}}{\gamma_{p,k}^{\rm th}}
-I_{p,k}^{\rm RZF}-\sigma_n^2.
\label{eq:rzf_private_interference_budget}
\end{equation}
Since $r_c>0$ implies $\alpha_c>0$, approximate common decoding requires $\alpha_c P c_k\geq\gamma_c^{\rm th}(V_k^{\rm RZF}+\rho_{r,k}\alpha_rPg_{r,k})$. \textcolor{black}{To express this requirement as a lower bound on the common-beam gain $c_k$, we define}
\begin{equation}
A_k\triangleq\frac{\gamma_c^{\rm th}V_k^{\rm RZF}}
{\alpha_cP},\qquad
B_k\triangleq\frac{\gamma_c^{\rm th}\rho_{r,k}\alpha_r}
{\alpha_c}.
\label{eq:rzf_common_gain_thresholds}
\end{equation}
The approximate common-decoding inequality becomes
\begin{equation}
c_k\geq A_k+B_kg_{r,k}.
\label{eq:rzf_common_gain_lower_bound}
\end{equation}
\textcolor{black}{Here, $A_k$ is the minimum common-beam gain required without sensing-stream interference, while $B_kg_{r,k}$ accounts for the additional gain required to overcome that interference.} Similarly, approximate private decoding requires
\begin{equation}
\rho_{c,k}\alpha_cPc_k
+\rho_{r,k}\alpha_rPg_{r,k}
\leq M_k^{\rm RZF}.
\label{eq:rzf_private_decoding_budget}
\end{equation}

\textcolor{black}{For imperfect SIC, $\rho_{c,k}>0$, we express~\eqref{eq:rzf_private_decoding_budget} as an upper bound on the common-beam gain by defining}
\begin{equation}
D_k\triangleq\frac{M_k^{\rm RZF}}
{\rho_{c,k}\alpha_cP},\qquad
E_k\triangleq\frac{\rho_{r,k}\alpha_r}
{\rho_{c,k}\alpha_c}.
\label{eq:rzf_private_gain_thresholds}
\end{equation}
\textcolor{black}{Combining the common- and private-decoding constraints gives the approximate full-decoding event}
\begin{equation}
\mathcal E_{{\rm comm},k}^{\rm RZF,DE}
=\left\{A_k+B_kg_{r,k}\leq c_k
\leq D_k-E_kg_{r,k}\right\}.
\label{eq:rzf_imperfect_sic_event}
\end{equation}
\textcolor{black}{Imperfect SIC thus imposes both a lower and an upper bound on the admissible common-beam gain. With perfect SIC ($\rho_{c,k}=0$), the residual common-stream interference vanishes, and the corresponding decoding event becomes}
\begin{equation}
\mathcal E_{{\rm comm},k}^{\rm RZF,DE}
=\left\{\begin{array}{l}
c_k\geq A_k+B_kg_{r,k},\\
\rho_{r,k}\alpha_rPg_{r,k}\leq M_k^{\rm RZF}
\end{array}\right\},\quad\rho_{c,k}=0.
\label{eq:rzf_perfect_sic_event}
\end{equation}
\textcolor{black}{For finite-dimensional evaluation,} averaging the decoding event over the joint law of $(c_k,g_{r,k})$ \textcolor{black}{conditioned on the available channel estimates, as in Section~III-D,} gives the success and outage evaluators:
\begin{equation}
\begin{aligned}
p_{s,k}^{\rm RZF,DE}
&\triangleq\Pr\!\left\{\mathcal E_{{\rm comm},k}^{\rm RZF,DE}\right\},\\
p_{{\rm out},k}^{\rm RZF,DE}
&\triangleq1-p_{s,k}^{\rm RZF,DE},\\
p_{{\rm out},{\rm wu}}^{\rm RZF,DE}
&\triangleq\max_{k\in\mathcal K}p_{{\rm out},k}^{\rm RZF,DE}.
\end{aligned}
\label{eq:rzf_worst_user_evaluator}
\end{equation}
{\color{black}
When the joint beam-gain distribution used in this evaluator is a product of exponential laws, the following closed-form specialization applies.
\begin{lemma}[Closed-form RZF-DE outage]
\label{lem:rzf_closed_form_outage}
Suppose $c_k$ and $g_{r,k}$ are independent exponential random variables with positive means $\Omega_{c,k}$ and $\Omega_{r,k}$, respectively. Define
{\color{black}
\begin{equation}
\Psi(x,g)\triangleq\begin{cases}
(1-e^{-xg})/x,&x\ne0,\\
g,&x=0.
\end{cases}
\label{eq:rzf_Psi_definition}
\end{equation}
}
For imperfect SIC ($\rho_{c,k}>0$) and $D_k>A_k$, the full-decoding success probability is
\begin{align}
p_{s,k}^{\rm RZF,DE}
={}&\frac{e^{-A_k/\Omega_{c,k}}}{\Omega_{r,k}}
\Psi\!\left(\frac{1}{\Omega_{r,k}}+\frac{B_k}{\Omega_{c,k}},g_k^\star\right)\nonumber\\
&-\frac{e^{-D_k/\Omega_{c,k}}}{\Omega_{r,k}}
\Psi\!\left(\frac{1}{\Omega_{r,k}}-\frac{E_k}{\Omega_{c,k}},g_k^\star\right),
\label{eq:rzf_exponential_success_closed_form}
\end{align}
where $g_k^\star=(D_k-A_k)/(B_k+E_k)$ when $B_k+E_k>0$.
For perfect SIC ($\rho_{c,k}=0$) and $M_k^{\rm RZF}\geq0$,
\begin{equation}
p_{s,k}^{\rm RZF,DE}=
\frac{e^{-A_k/\Omega_{c,k}}}{\Omega_{r,k}}
\Psi\!\left(\frac{1}{\Omega_{r,k}}+\frac{B_k}{\Omega_{c,k}},g_k^\star\right),
\label{eq:rzf_perfect_sic_closed_form}
\end{equation}
where $g_k^\star=M_k^{\rm RZF}/(\rho_{r,k}\alpha_rP)$ when $\rho_{r,k}\alpha_r>0$. In both cases, $g_k^\star=+\infty$ when sensing-stream interference is absent, with $\Psi$ evaluated by its corresponding limit. The success probability is zero when the respective stated feasibility condition fails. In the absence of sensing-stream interference, only the exponential marginal law of $c_k$ is required.
\end{lemma}
\begin{IEEEproof}
See Appendix~\ref{app:rzf_distribution_reductions}.
\end{IEEEproof}
For the generally correlated, noncentral gains under conditional CSIT, the joint-distribution evaluator in Appendix~\ref{app:rzf_distribution_reductions} applies.
}

\section{Rank-Conditioned Sensing Feasibility}
\label{sec:sensing_feasibility}

{\color{black}
We now examine sensing feasibility for the general finite-dimensional system of Section~\ref{sec:system_model}, without imposing the RZF evaluation assumptions of Section~\ref{subsec:rzf_de_evaluator}. On the sensing side, increasing transmit power strengthens both the target return and the signal-dependent clutter. We first characterize detection for each realized finite-CPI waveform, then establish sensing-outage reliability over random waveform blocks and relate it to the transmit covariance.
}

\subsection{Exact Finite-CPI Detection Model}
\label{subsec:finite_cpi_detection}

\noindent\textit{\textcolor{black}{Assumptions} (Known-covariance finite-CPI sensing model)\textcolor{black}{:}}
\textcolor{black}{These assumptions govern the sensing analysis, including its subsequent use in the joint feasibility analysis.}
\textcolor{black}{The sensing receiver knows the transmitted waveform block $\mathbf X$ and the positive-definite disturbance covariance $\mathbf R_{\mathrm{IN}}(\mathbf R_x)$ of Section~\ref{subsec:sensing_model}. Conditioned on the transmitted block and its transmit covariance, the disturbance vectors $\mathbf n[\ell]$ are independent across snapshots and follow the same proper complex Gaussian distribution under target absence and presence.} The target response $\mathbf H_T$ is fixed over the CPI but unknown to the receiver.

We test target absence, $\mathcal H_0$, against target presence, $\mathcal H_1$:
\begin{equation}
\mathcal H_0:\ \mathbf Y=\mathbf N,
\qquad
\mathcal H_1:\ \mathbf Y=\mathbf H_T\mathbf X+\mathbf N.
\label{eq:sensing_hypotheses}
\end{equation}
\textcolor{black}{The detection problem is formulated for a prescribed target response to isolate the effect of signal-dependent clutter on finite-power sensing feasibility. The formulation does not restrict $\mathbf H_T$ to a rank-one response and can accommodate aggregate coherent returns consistent with~\eqref{eq:sensing_hypotheses}. Individual detection and resolution of multiple targets are beyond the scope of the present work.}

Let $d_X\triangleq\operatorname{rank}(\mathbf X)$ denote the realized waveform rank. For a given transmit covariance, define the whitened observation $\widetilde{\mathbf Y}\triangleq\mathbf R_{\mathrm{IN}}(\mathbf R_x)^{-1/2}\mathbf Y$ and the orthogonal projector $\mathbf P_X$ onto the row space of $\mathbf X$:
\begin{equation}
\mathbf P_X\triangleq\mathbf X^H(\mathbf X\mathbf X^H)^\dagger\mathbf X.
\label{eq:sensing_row_projector}
\end{equation}
Maximizing the target-present likelihood over the unknown response gives the matched-subspace generalized likelihood ratio test (GLRT) \cite{Scharf1994MatchedSubspace,Kay1998Detection} with statistic
\begin{equation}
\mathcal T_X\triangleq2\|\widetilde{\mathbf Y}\mathbf P_X\|_F^2.
\label{eq:sensing_glrt_statistic}
\end{equation}
Let $\Lambda_X$ denote the exact noncentrality parameter (NCP) of the finite-CPI detection statistic:
\begin{equation}
\Lambda_X(P,\theta)\triangleq
2\operatorname{tr}\!\left[
\mathbf R_{\mathrm{IN}}(\mathbf R_x(P,\theta))^{-1}
\mathbf H_T\mathbf X\mathbf X^H\mathbf H_T^H\right].
\label{eq:sensing_block_ncp}
\end{equation}
\textcolor{black}{Conditioned on the transmitted block with $d_X>0$, the test statistic has distributions}
\begin{equation}
\mathcal T_X\sim
\begin{cases}
\chi^2_{2N_r d_X},&\mathcal H_0,\\
\chi^2_{2N_r d_X}(\Lambda_X),&\mathcal H_1.
\end{cases}
\label{eq:sensing_glrt_distributions}
\end{equation}

\textcolor{black}{For detection targets $0<P_{\mathrm{FA}}^{\max}<P_D^{\min}<1$ and rank $d>0$, let} $\xi_{\mathrm{FA}}(d)$ be the $(1-P_{\mathrm{FA}}^{\max})$ quantile of the central chi-square law with $2N_rd$ degrees of freedom. For the minimum detection probability $P_D^{\min}$, let $\Lambda_{\min}(d)$ be the smallest NCP for which the noncentral chi-square tail above $\xi_{\mathrm{FA}}(d)$ is at least $P_D^{\min}$. Let $P_D$ denote the achieved detection probability under $\mathcal H_1$. \textcolor{black}{For $d_X=0$, the test statistic is identically zero under both hypotheses, and the observations cannot distinguish them. Such blocks cannot meet $P_D^{\min}>P_{\mathrm{FA}}^{\max}$ and are counted as sensing failures by setting $\Lambda_{\min}(0)=+\infty$.} The finite-CPI requirement is
\begin{equation}
P_D\ge P_D^{\min}
\quad\Longleftrightarrow\quad
\Lambda_X(P,\theta)\ge\Lambda_{\min}(d_X).
\label{eq:sensing_detection_ncp_requirement}
\end{equation}
The threshold is calibrated to the rank of the \emph{realized} waveform, not the number of scheduled streams.

To connect that rank with the transmitted signals, \textcolor{black}{define the} active-stream set \textcolor{black}{as}
\[
{\color{black}
\begin{aligned}
\mathcal A \triangleq
&\{\mathrm c\}
\cup\{(\mathrm p,k):k\in\mathcal K,\ \beta_k>0\}\\
&\cup\{\mathrm r:\alpha_r>0\},
\end{aligned}}
\]
\textcolor{black}{where $\mathrm c$, $(\mathrm p,k)$, and $\mathrm r$ index the common, $k$th private, and dedicated sensing streams, respectively.} \textcolor{black}{Let $\mathbf W_{\mathcal A}\in\mathbb C^{N_t\times|\mathcal A|}$ collect the active unit-norm beamformers as columns, and let $\mathbf S_{\mathcal A}\in\mathbb C^{|\mathcal A|\times L}$ collect the corresponding symbol sequences $[s_a[1],\ldots,s_a[L]]$ as rows, where $s_a[\ell]$ is the symbol of stream $a$ in~\eqref{eq:tx_signal}. For each $a\in\mathcal A$, denote its positive power fraction by $\delta_a$ and define $\mathbf D_{\mathcal A}\triangleq\operatorname{diag}(\delta_a:a\in\mathcal A)$ using the same stream ordering as the columns of $\mathbf W_{\mathcal A}$ and the rows of $\mathbf S_{\mathcal A}$. From~\eqref{eq:tx_signal} and~\eqref{eq:alpha_constraints}, the transmitted block can be written as $\mathbf X(P)=\sqrt P\,\mathbf X_0$, where $\mathbf X_0$ is the waveform block normalized to unit average transmit power. Its representation and the normalized transmit covariance in~\eqref{eq:tx_covariance} are}

\begin{equation}
\begin{aligned}
\mathbf X_0&\triangleq\mathbf W_{\mathcal A}
\mathbf D_{\mathcal A}^{1/2}\mathbf S_{\mathcal A},\\
\mathbf R_x(\theta)&=\mathbf W_{\mathcal A}
\mathbf D_{\mathcal A}\mathbf W_{\mathcal A}^H.
\end{aligned}
\label{eq:sensing_design_matched_block}
\end{equation}
\textcolor{black}{Let $d_R\triangleq\operatorname{rank}(\mathbf R_x(\theta))=\operatorname{rank}(\mathbf W_{\mathcal A})$. Since power scaling preserves rank for $P>0$, the realized waveform rank satisfies}
\begin{equation}
\textcolor{black}{d_X=\operatorname{rank}(\mathbf X_0)\le\min\{L,d_R\}.}
\label{eq:sensing_rank_bound}
\end{equation}
If $\mathbf S_{\mathcal A}$ has full row rank, which requires $L\ge|\mathcal A|$, then $d_X=d_R$; otherwise the waveform rank may be smaller. \textcolor{black}{The normalized transmit covariance $\mathbf R_x(\theta)$ is determined before transmission, whereas the empirical covariance $\mathbf X_0\mathbf X_0^H/L$ depends on the realized symbol block. The two therefore need not coincide.}

\textcolor{black}{Using the disturbance covariance in~\eqref{eq:disturbance_covariance} and the power scaling in~\eqref{eq:tx_covariance}, we write $\mathbf R_{\mathrm{IN}}(P\mathbf R_x(\theta))=\mathbf R_b+P\mathbf C$. To separate the power dependence of the disturbance and target return, define}
\begin{equation}
\begin{aligned}
\mathbf R_b&\triangleq\sigma_r^2\mathbf R_0,\qquad
\mathbf C\triangleq\mathbf H_I\mathbf R_x(\theta)\mathbf H_I^H,\\
\mathbf S_X&\triangleq\mathbf H_T\mathbf X_0\mathbf X_0^H\mathbf H_T^H.
\end{aligned}
\label{eq:sensing_modal_covariances}
\end{equation}
\textcolor{black}{Whitening the received sensing block by $\mathbf R_b^{-1/2}$ transforms the signal-independent disturbance covariance into the identity matrix and the clutter covariance into $P\mathbf R_b^{-1/2}\mathbf C\mathbf R_b^{-1/2}$. The normalized whitened clutter covariance admits the eigendecomposition}
\begin{equation}
\mathbf R_b^{-1/2}\mathbf C\mathbf R_b^{-1/2}
=\mathbf U\operatorname{diag}(\lambda_1,\ldots,\lambda_{N_r})\mathbf U^H.
\label{eq:sensing_clutter_eigendecomposition}
\end{equation}
\textcolor{black}{where $\lambda_i\ge0$ are its eigenvalues and $\mathbf U$ collects the corresponding orthonormal eigenvectors $\mathbf u_i$.}
Let $s_{X,i}$ be the nonnegative target energy in the $i$th whitened receive mode, and let $s_{X,0}$ be the total target energy in clutter-null modes:
\begin{equation}
\begin{aligned}
s_{X,i}&\triangleq\mathbf u_i^H\mathbf R_b^{-1/2}
\mathbf S_X\mathbf R_b^{-1/2}\mathbf u_i,\\
s_{X,0}&\triangleq\sum_{i:\lambda_i=0}s_{X,i}.
\end{aligned}
\label{eq:sensing_modal_target_weights}
\end{equation}
Here $\lambda_i$ measures clutter coupling and $s_{X,i}$ measures target illumination of the same receive mode.

{\color{black}
For a fixed normalized design $\theta$ and realized waveform block, define the block-level sensing critical power as
\begin{equation}
P_{{\rm crit},X}^{\rm sen}(\mathbf X_0;\theta)
\triangleq\inf\{P>0:\Lambda_X(P,\theta)\ge\Lambda_{\min}(d_X)\},
\label{eq:sensing_block_critical_power}
\end{equation}
with value $+\infty$ if the set is empty. Define $c_X\triangleq2\sum_{i:\lambda_i>0}s_{X,i}/\lambda_i^2$, the coefficient governing the approach to a finite NCP ceiling.
}
\begin{theorem}[Finite-CPI sensing critical power under signal-dependent clutter]
\label{thm:sensing_critical_power}
\textcolor{black}{Fix a normalized design $\theta$ and a corresponding realization of the normalized waveform block $\mathbf X_0$ in~\eqref{eq:sensing_design_matched_block}. With only the total power $P$ varying, the exact finite-CPI NCP is}
\begin{equation}
\Lambda_X(P)=2P\sum_{i=1}^{N_r}
\frac{s_{X,i}}{1+P\lambda_i}.
\label{eq:sensing_modal_block_ncp}
\end{equation}
\textcolor{black}{It is continuous and nondecreasing in $P$, and strictly increasing whenever the target return is nonzero.}

\textcolor{black}{If $s_{X,0}>0$, then $\Lambda_X(P)=2s_{X,0}P+O(1)$, and the sensing requirement is feasible at finite power for any finite required NCP $\Lambda_{\min}(d_X)$. If $s_{X,0}=0$, the NCP instead has the finite ceiling}
\begin{equation}
\Lambda_{X,\infty}\triangleq
2\sum_{i:\lambda_i>0}\frac{s_{X,i}}{\lambda_i},
\label{eq:sensing_block_ncp_ceiling}
\end{equation}
and
\begin{equation}
P_{{\rm crit},X}^{\rm sen}<\infty
\quad\Longleftrightarrow\quad
\Lambda_{\min}(d_X)<\Lambda_{X,\infty}.
\label{eq:sensing_block_finite_power_test}
\end{equation}
\textcolor{black}{When $\Lambda_{\min}(d_X)=\Lambda_{X,\infty}$, the required NCP is approached only asymptotically and cannot be attained at finite power. In the finite-ceiling case,}
\begin{equation}
\Lambda_{X,\infty}-\Lambda_X(P)
=\frac{c_X}{P}+o(P^{-1}),
\label{eq:sensing_ceiling_gap}
\end{equation}
\textcolor{black}{and, for a positive finite ceiling as $\Lambda_{\min}(d_X)\uparrow\Lambda_{X,\infty}$,}
\begin{equation}
P_{{\rm crit},X}^{\rm sen}\sim
\frac{c_X}{\Lambda_{X,\infty}-\Lambda_{\min}(d_X)}.
\label{eq:sensing_critical_power_divergence}
\end{equation}
\end{theorem}
\noindent\emph{Proof.} Appendix~\ref{app:sensing_proofs}.

\textcolor{black}{Theorem~\ref{thm:sensing_critical_power} distinguishes two sensing regimes according to whether the target return has a component in the clutter-null receive subspace. Since $\operatorname{rank}(\mathbf C)\leq d_R\leq N_t$, such a subspace necessarily exists when $N_r>N_t$, although unbounded NCP growth requires nonzero target energy in that subspace. When $N_r\leq N_t$, the clutter covariance may be full rank, resulting in a finite NCP ceiling. Near a positive finite ceiling, the required transmit power diverges inversely with the gap between the ceiling and the required NCP.}

\subsection{Operational Finite-CPI Sensing Reliability}
\label{subsec:operational_sensing_outage}

\textcolor{black}{Under the random-symbol model of Section~II-A, the normalized design $\theta$ and stream rates are fixed before transmission.} \textcolor{black}{Conditional on $\theta$, the random symbol matrix $\mathbf S_{\mathcal A}$ determines the normalized waveform block $\mathbf X_0$. Its rank $d_X$ may vary across realizations, since finite blocks of discrete symbols can exhibit linear dependence.} Let $T^{\rm sen}(\mathbf S_{\mathcal A};\theta)$ be the minimum power required by that block, including its realized-rank detection threshold:
\begin{equation}
T^{\rm sen}(\mathbf S_{\mathcal A};\theta)
\textcolor{black}{\triangleq P_{{\rm crit},X}^{\rm sen}(\mathbf X_0;\theta),}
\label{eq:sensing_random_required_power}
\end{equation}
with the convention $T^{\rm sen}=+\infty$ if no finite power satisfies the requirement. The operational sensing-outage probability and its reliability-level critical power are
\begin{equation}
\begin{aligned}
p_{\rm out}^{\rm sen}(P,\theta)
&\triangleq\textcolor{black}{\Pr}
\{T^{\rm sen}(\mathbf S_{\mathcal A};\theta)>P\mid\theta\},\\
P_{\rm crit,out}^{\rm sen}(\theta;\epsilon_s)
&\triangleq\inf\{P>0:p_{\rm out}^{\rm sen}(P,\theta)\le\epsilon_s\}.
\end{aligned}
\label{eq:sensing_operational_outage}
\end{equation}
The latter is $+\infty$ if the admissible set is empty. Unlike a detector evaluated only for an average waveform, this outage event recalibrates the GLRT for the rank of each realized CPI.

\begin{corollary}[Finite-CPI sensing-outage floor and operational critical power]
\label{cor:sensing_outage_floor}
For every fixed design $\theta$, define the high-power sensing-outage floor by
\begin{equation}
p_{{\rm out},\infty}^{\rm sen}(\theta)
\triangleq\textcolor{black}{\Pr}
\{T^{\rm sen}(\mathbf S_{\mathcal A};\theta)=+\infty\mid\theta\}.
\label{eq:sensing_outage_floor}
\end{equation}
Then
\begin{equation}
\lim_{P\to\infty}p_{\rm out}^{\rm sen}(P,\theta)
=p_{{\rm out},\infty}^{\rm sen}(\theta).
\label{eq:sensing_outage_floor_limit}
\end{equation}
Writing $\Lambda_{X,\infty}\triangleq\lim_{P\to\infty}\Lambda_X(P)$ for each block, the floor can also be expressed as
\begin{equation}
p_{{\rm out},\infty}^{\rm sen}(\theta)
=\textcolor{black}{\Pr}
\{\Lambda_{X,\infty}\le\Lambda_{\min}(d_X)\mid\theta\}.
\label{eq:sensing_outage_floor_modal}
\end{equation}
Consequently,
\begin{equation}
\begin{aligned}
p_{{\rm out},\infty}^{\rm sen}(\theta)<\epsilon_s
&\ \Longrightarrow\ P_{\rm crit,out}^{\rm sen}(\theta;\epsilon_s)<\infty,\\
p_{{\rm out},\infty}^{\rm sen}(\theta)>\epsilon_s
&\ \Longrightarrow\ P_{\rm crit,out}^{\rm sen}(\theta;\epsilon_s)=+\infty.
\end{aligned}
\label{eq:sensing_floor_finite_power_test}
\end{equation}
If $p_{{\rm out},\infty}^{\rm sen}(\theta)=\epsilon_s$, finite critical power exists if and only if some finite $P_0$ satisfies
\begin{equation}
\textcolor{black}{\Pr}
\{P_0<T^{\rm sen}(\mathbf S_{\mathcal A};\theta)<+\infty\mid\theta\}=0.
\label{eq:sensing_floor_equality_boundary}
\end{equation}
\end{corollary}
\noindent\emph{Proof.} The events $\{T^{\rm sen}>P\}$ decrease to $\{T^{\rm sen}=+\infty\}$ as $P\to\infty$, giving the limit by continuity of probability from above. Theorem~\ref{thm:sensing_critical_power} identifies the blocks with infinite required power. The finite-critical-power statements follow from the same tail argument as Corollary~\ref{cor:comm_outage_floor}.

\subsection{Covariance-Level Metric for Pre-Transmission Design}
\label{subsec:sensing_covariance_metric}

Operational sensing reliability depends on the realized block. For pre-transmission evaluation, the symbol-averaged transmit covariance gives a simpler NCP metric. Let $\mathbf S_R\triangleq\mathbf H_T\mathbf R_x(\theta)\mathbf H_T^H$ be the normalized target-return covariance, and let $s_{R,i}\triangleq\mathbf u_i^H\mathbf R_b^{-1/2}\mathbf S_R\mathbf R_b^{-1/2}\mathbf u_i$ denote its target energy in the whitened clutter modes of \eqref{eq:sensing_clutter_eigendecomposition}. Define the covariance-level NCP $\Lambda(P,\theta)$ by
\begin{equation}
\Lambda(P,\theta)\triangleq
2L\operatorname{tr}\!\left[
\mathbf R_{\mathrm{IN}}(P\mathbf R_x(\theta))^{-1}
\mathbf H_T(P\mathbf R_x(\theta))\mathbf H_T^H\right].
\label{eq:sensing_covariance_ncp_definition}
\end{equation}
Its modal expression is
\begin{equation}
\Lambda(P,\theta)=2LP\sum_{i=1}^{N_r}
\frac{s_{R,i}}{1+P\lambda_i}.
\label{eq:sensing_covariance_ncp_modal}
\end{equation}
Thus the same target--clutter decomposition applies, but with the block modal weights $s_{X,i}$ replaced by $Ls_{R,i}$. In particular, $\mathbf X_0\mathbf X_0^H=L\mathbf R_x(\theta)$ implies $\Lambda_X(P)=\Lambda(P,\theta)$; this equality need not hold for a random finite block.

\begin{proposition}[Covariance NCP as the mean finite-CPI NCP]
\label{prop:sensing_covariance_mean_ncp}
Fix a pre-transmission design $\theta$ and a total power $P$. Suppose the active stream symbols are mutually independent, zero mean, and unit variance, with beams and power fractions fixed independently of their realization. Then
\begin{equation}
\mathbb E_{\mathbf S_{\mathcal A}}
\bigl[\mathbf X(P)\mathbf X(P)^H\mid\theta\bigr]
=L\mathbf R_x(P,\theta),
\label{eq:sensing_block_second_moment}
\end{equation}
and, for the known-covariance detection model,
\begin{equation}
\mathbb E_{\mathbf S_{\mathcal A}}
\bigl[\Lambda_X(P,\theta)\mid\theta\bigr]
=\Lambda(P,\theta).
\label{eq:sensing_mean_ncp_identity}
\end{equation}
\end{proposition}
\noindent\emph{Proof.} Zero mean and independence remove the cross-stream terms in the block second moment, proving \eqref{eq:sensing_block_second_moment}. Since the disturbance covariance is fixed given $P$ and $\theta$, taking the conditional expectation inside the trace of \eqref{eq:sensing_block_ncp} yields \eqref{eq:sensing_mean_ncp_identity}.

\textcolor{black}{Proposition~\ref{prop:sensing_covariance_mean_ncp} establishes the conditional mean of the block NCP. Under Gaussian signaling, its distribution can also be characterized explicitly.} Suppose the entries of
$\mathbf{S}_{\mathcal{A}}$ are independent and distributed
as $\mathcal{CN}(0,1)$. Let
$\mathbf{V}_{\mathcal{A}} \triangleq
\mathbf{W}_{\mathcal{A}}\mathbf{D}_{\mathcal{A}}^{1/2}$
\textcolor{black}{and define the positive semidefinite matrix $\mathbf G(P,\theta)\in\mathbb C^{|\mathcal A|\times|\mathcal A|}$}
\begin{equation}
    \mathbf{G}(P,\theta)
    \triangleq
    P\mathbf{V}_{\mathcal{A}}^{H}\mathbf{H}_{T}^{H}
    (\mathbf{R}_{b}+P\mathbf{C})^{-1}
    \mathbf{H}_{T}\mathbf{V}_{\mathcal{A}}.
    \label{eq:gaussian_ncp_matrix}
\end{equation}
{\color{black}
\begin{lemma}[Finite-CPI sensing reliability under Gaussian signaling]
\label{lem:gaussian_sensing_reliability}
Under the stated Gaussian signaling model, let $b_i(P,\theta)$, $i=1,\ldots,|\mathcal A|$,
denote the eigenvalues of $\mathbf G(P,\theta)$, and let $Z_i$ be independent
Gamma random variables with shape $L$ and unit scale.
The block NCP satisfies
{\color{black}
\begin{equation}
    \Lambda_X(P,\theta)
    \overset{d}{=}
    2\sum_{i=1}^{|\mathcal{A}|}b_i(P,\theta)Z_i.
    \label{eq:gaussian_block_ncp_distribution}
\end{equation}
}
Moreover, Gaussian signaling yields
$d_X=\min\{L,d_R\}$ almost surely.
The operational sensing-outage probability is therefore
{\color{black}
\begin{equation}
    p_{\mathrm{out}}^{\mathrm{sen}}(P,\theta)
    =
    \Pr\left\{
    2\sum_{i=1}^{|\mathcal{A}|}b_i(P,\theta)Z_i
    <\Lambda_{\min}(\min\{L,d_R\})
    \right\}.
    \label{eq:gaussian_sensing_outage}
\end{equation}
}
The corresponding conditional mean and variance are
{\color{black}
\begin{align}
    \mathbb{E}[\Lambda_X(P,\theta)\mid\theta]
    &=2L\sum_{i=1}^{|\mathcal{A}|}b_i(P,\theta),\\
    \operatorname{Var}[\Lambda_X(P,\theta)\mid\theta]
    &=4L\sum_{i=1}^{|\mathcal{A}|}b_i^2(P,\theta).
    \label{eq:gaussian_ncp_moments}
\end{align}
}
\end{lemma}
\begin{IEEEproof}
See Appendix~\ref{app:sensing_proofs}.
\end{IEEEproof}
}
The mean coincides with the covariance NCP in
Proposition~\ref{prop:sensing_covariance_mean_ncp}, while the variance quantifies the
finite-CPI dispersion about this mean. The distributional
representation permits sensing-outage evaluation without
explicitly generating the transmitted waveform blocks.

For the covariance counterpart of Theorem~\ref{thm:sensing_critical_power}, let $s_{R,0}\triangleq\sum_{i:\lambda_i=0}s_{R,i}$ be the normalized target energy in clutter-null modes. The high-power covariance-level NCP is
\begin{equation}
\Lambda_\infty(\theta)\triangleq
\lim_{P\to\infty}\Lambda(P,\theta)
=\begin{cases}
+\infty,&s_{R,0}>0,\\[0.4ex]
\displaystyle 2L\sum_{i:\lambda_i>0}\frac{s_{R,i}}{\lambda_i},
&s_{R,0}=0.
\end{cases}
\label{eq:sensing_covariance_ncp_ceiling}
\end{equation}
For a specified positive detector rank $d$ with $\Lambda_{\min}(d)>0$, define the covariance-level sensing critical power
\begin{equation}
P_{\rm crit,cov}^{\rm sen}(\theta,d)
\triangleq\inf\{P>0:\Lambda(P,\theta)\ge\Lambda_{\min}(d)\},
\label{eq:sensing_covariance_critical_power}
\end{equation}
with value $+\infty$ if the set is empty. The exact finite-power test for this \emph{mean-NCP surrogate} is
\begin{equation}
P_{\rm crit,cov}^{\rm sen}(\theta,d)<\infty
\quad\Longleftrightarrow\quad
\Lambda_\infty(\theta)>\Lambda_{\min}(d).
\label{eq:sensing_covariance_finite_power_test}
\end{equation}
The inequality is strict because a finite NCP ceiling is approached but not attained at finite power. The joint reliability analysis uses $P_{\rm crit,out}^{\rm sen}(\theta;\epsilon_s)$ from Corollary~\ref{cor:sensing_outage_floor}; the covariance-level ceiling is retained for pre-transmission evaluation and sufficient \textcolor{black}{feasibility conditions}.

\section{Joint Feasibility and Critical Power}
\label{sec:joint_feasibility}

Sections~\ref{sec:communication_feasibility} and~\ref{sec:sensing_feasibility} characterize the power needed to satisfy communication and sensing reliability separately. We now require both at the same transmit power. The resulting fixed-design critical power leads to an exact comparison of Modes C and H over their \textcolor{black}{admissible} beam policies and rate splits, followed by a spatial condition under which the dedicated sensing stream changes finite-power feasibility.

\subsection{Fixed-Design Joint Critical Power}
\label{subsec:joint_fixed_design}

Fix a normalized design $\theta$, its stream rates, and the reliability targets $\epsilon_u$ and $\epsilon_s$. The communication constraint is the worst-user full-decoding outage bound of Section~III-D; the sensing constraint is the rank-calibrated finite-CPI outage bound of Section~IV-B. Define the joint reliability critical power as
\begin{equation}
\begin{aligned}
P_{\mathrm{crit,rel}}^{\mathrm{joint}}(\theta)
\triangleq\inf\bigl\{P>0:\;&p_{\mathrm{out,wu}}^{\mathrm{comm}}(P,\theta)\le\epsilon_u,\\
&p_{\mathrm{out}}^{\mathrm{sen}}(P,\theta)\le\epsilon_s\bigr\},
\end{aligned}
\label{eq:joint_reliability_critical_power}
\end{equation}
with value $+\infty$ if the set is empty.

\begin{corollary}[Fixed-design joint reliability critical power]
\label{cor:fixed_design_joint_power}
For every fixed normalized design $\theta$,
\begin{equation}
\begin{aligned}
P_{\mathrm{crit,rel}}^{\mathrm{joint}}(\theta)
=\max\bigl\{
&P_{\mathrm{crit,wu}}^{\mathrm{comm}}(\theta;\epsilon_u),\\
&P_{\mathrm{crit,out}}^{\mathrm{sen}}(\theta;\epsilon_s)
\bigr\}.
\end{aligned}
\label{eq:joint_critical_power_maximum}
\end{equation}
In particular, the joint critical power is infinite if either component critical power is infinite.
\end{corollary}
\noindent\emph{Proof.} Both outage probabilities are nonincreasing in $P$ by the required-power representations of Sections~III-D and~IV-B. The powers satisfying both bounds are therefore precisely the intersection of two upper intervals. Its infimum is the larger component critical power.

Joint feasibility is governed by the larger required power of the two marginal reliability constraints.

\subsection{\textcolor{black}{Finite-Power Feasibility over Signaling Families}}
\label{subsec:joint_signaling_family}

\textcolor{black}{For prescribed total-user rates $\mathbf r$, joint feasibility depends on the rate split, stream-power fractions, and beam directions. We first consider fixed stream rates and then optimize over the admissible rate splits.}

For $m\in\{C,H\}$, fix a stream-rate tuple $\mathbf r_{\mathrm{str}}=(r_c,r_{p,1},\ldots,r_{p,K})^T$ with $r_c>0$. Let $\Theta_m(\mathbf r_{\mathrm{str}})\subseteq\Theta_m$ \textcolor{black}{denote the family of admissible Mode-$m$ transmission designs} whose stream powers obey the rate-support convention in~\eqref{eq:stream_support_convention}. A design can be jointly feasible at finite power only if its worst-user communication critical power is finite. Define the communication-feasible subset
\begin{equation}
\begin{aligned}
\mathcal D_m^{\mathrm{comm}}(\mathbf r_{\mathrm{str}})
\triangleq\bigl\{\theta\in\Theta_m(\mathbf r_{\mathrm{str}}):
P_{\mathrm{crit,wu}}^{\mathrm{comm}}(\theta;\epsilon_u)<\infty\bigr\}.
\end{aligned}
\label{eq:joint_comm_feasible_family}
\end{equation}
\textcolor{black}{Among communication-feasible designs, define the supremum of the high-power sensing success probability as}
\begin{equation}
\Xi_m(\mathbf r_{\mathrm{str}})
\triangleq\sup_{\theta\in\mathcal D_m^{\mathrm{comm}}(\mathbf r_{\mathrm{str}})}
\left[1-p_{\mathrm{out},\infty}^{\mathrm{sen}}(\theta)\right],
\label{eq:joint_family_high_power_success}
\end{equation}
where the supremum of an empty set is defined as zero. \textcolor{black}{The infimum of the joint critical power over the corresponding signaling family is}
\begin{equation}
P_{m,\mathrm{rel}}^{\star}(\mathbf r_{\mathrm{str}})
\triangleq\inf_{\theta\in\Theta_m(\mathbf r_{\mathrm{str}})}
P_{\mathrm{crit,rel}}^{\mathrm{joint}}(\theta),
\label{eq:joint_family_critical_power}
\end{equation}
\textcolor{black}{with the infimum over an empty set equal to} $+\infty$.

\textcolor{black}{To optimize over common-rate shares for prescribed total-user rates $\mathbf r$, define the set of admissible positive-common-rate splits} $\mathcal A_{\mathrm{split}}^+(\mathbf r)$ to contain share vectors $\mathbf r_c^{\mathrm{sh}}=(r_{c,1}^{\mathrm{sh}},\ldots,r_{c,K}^{\mathrm{sh}})^T$ satisfying $0\le r_{c,k}^{\mathrm{sh}}\le r_k$ for all $k$ and $\sum_k r_{c,k}^{\mathrm{sh}}>0$. Each vector induces $r_c=\sum_k r_{c,k}^{\mathrm{sh}}$ and $r_{p,k}=r_k-r_{c,k}^{\mathrm{sh}}$ as in~\eqref{eq:rate_split_relations}; let $\mathbf r_{\mathrm{str}}(\mathbf r_c^{\mathrm{sh}})$ denote that induced stream-rate tuple. {\color{black}
The corresponding signaling family is
\begin{equation*}
\Theta_m^+(\mathbf r)\triangleq
\bigcup_{\mathbf r_c^{\mathrm{sh}}\in\mathcal A_{\mathrm{split}}^+(\mathbf r)}
\Theta_m\bigl(\mathbf r_{\mathrm{str}}(\mathbf r_c^{\mathrm{sh}})\bigr).
\end{equation*}
Optimizing the quantities in~\eqref{eq:joint_family_high_power_success} and~\eqref{eq:joint_family_critical_power} over the admissible rate splits gives
}
\begin{equation}
\begin{aligned}
P_{m,\mathrm{rel}}^{\star,+}(\mathbf r)
&\triangleq\inf_{\mathbf r_c^{\mathrm{sh}}\in\mathcal A_{\mathrm{split}}^+(\mathbf r)}
P_{m,\mathrm{rel}}^{\star}\bigl(\mathbf r_{\mathrm{str}}(\mathbf r_c^{\mathrm{sh}})\bigr),\\
\Xi_m^+(\mathbf r)
&\triangleq\sup_{\mathbf r_c^{\mathrm{sh}}\in\mathcal A_{\mathrm{split}}^+(\mathbf r)}
\Xi_m\bigl(\mathbf r_{\mathrm{str}}(\mathbf r_c^{\mathrm{sh}})\bigr).
\end{aligned}
\label{eq:joint_total_rate_optimization}
\end{equation}
This optimization includes common-only users and the all-common endpoint, but not the all-private boundary $r_c=0$.

\textcolor{black}{Structural necessity is defined relative to the admissible signaling families: a dedicated sensing stream is structurally necessary if no admissible Mode-C design satisfies both reliability requirements at any finite power, whereas at least one admissible Mode-H design does. The following theorem characterizes joint finite-power feasibility through the supremum of the high-power sensing success probabilities of communication-feasible designs.}

\begin{theorem}[\textcolor{black}{Joint finite-power feasibility and structural necessity}]
\label{thm:joint_criticality}
Fix $\epsilon_u$, $\epsilon_s$, $P_{\mathrm{FA}}^{\max}$, $P_D^{\min}$, the \textcolor{black}{admissible} beam policies, and the pre-transmission information.

\emph{1) Fixed stream rates:} \textcolor{black}{For either mode $m\in\{C,H\}$, the following implications hold:}
\begin{equation}
\begin{aligned}
\Xi_m(\mathbf r_{\mathrm{str}})>1-\epsilon_s
&\Longrightarrow P_{m,\mathrm{rel}}^{\star}(\mathbf r_{\mathrm{str}})<\infty,\\
\Xi_m(\mathbf r_{\mathrm{str}})<1-\epsilon_s
&\Longrightarrow P_{m,\mathrm{rel}}^{\star}(\mathbf r_{\mathrm{str}})=+\infty.
\end{aligned}
\label{eq:joint_family_strict_feasibility}
\end{equation}
\textcolor{black}{If $\Xi_m(\mathbf r_{\mathrm{str}})=1-\epsilon_s$, the joint critical power is finite if and only if there exists a design $\theta\in\mathcal D_m^{\mathrm{comm}}(\mathbf r_{\mathrm{str}})$ for which $p_{\mathrm{out},\infty}^{\mathrm{sen}}(\theta)=\epsilon_s$ and condition~\eqref{eq:sensing_floor_equality_boundary} holds.}

\emph{2) Fixed total-user rates:} The same strict-side tests hold with $\Xi_m^+(\mathbf r)$ and $P_{m,\mathrm{rel}}^{\star,+}(\mathbf r)$ in place of their fixed-stream-rate counterparts. At equality, the qualifying design may use any split in $\mathcal A_{\mathrm{split}}^+(\mathbf r)$.

\emph{3) Structural necessity:} A dedicated sensing stream is \textcolor{black}{structurally necessary} for the total-user-rate vector $\mathbf r$ if and only if
\begin{equation}
P_{C,\mathrm{rel}}^{\star,+}(\mathbf r)=+\infty,
\qquad
P_{H,\mathrm{rel}}^{\star,+}(\mathbf r)<+\infty.
\label{eq:joint_structural_necessity_exact}
\end{equation}
When neither $\Xi_C^+(\mathbf r)$ nor $\Xi_H^+(\mathbf r)$ equals $1-\epsilon_s$, this is equivalent to
\begin{equation}
\Xi_C^+(\mathbf r)<1-\epsilon_s<\Xi_H^+(\mathbf r).
\label{eq:joint_structural_necessity_strict}
\end{equation}
\end{theorem}
\noindent\emph{Proof.} Appendix~D.

\textcolor{black}{Theorem~\ref{thm:joint_criticality} reduces the finite-power feasibility problem to a comparison between the attainable high-power sensing reliability and the prescribed reliability target. Thus, structural necessity can be established without an explicit search over transmit power when the mode-specific reliability limits are known, with equality cases resolved by the boundary-attainment condition.}

\subsection{\textcolor{black}{Sufficient Conditions} for Structural Necessity \textcolor{black}{of a Dedicated Sensing Stream}}
\label{subsec:joint_target_clutter_certificate}

\textcolor{black}{Applying Theorem~\ref{thm:joint_criticality} may require searching over the admissible transmission designs and rate splits.} A sufficient condition can instead be obtained from the spatial relation between target illumination and clutter. We first bound Mode-C sensing success using the covariance metric, then identify a Mode-H direction whose target return escapes the clutter subspace.

Consider all admissible Mode-C designs and positive-common-rate splits for the prescribed $\mathbf r$. \textcolor{black}{Let $\mathcal D_{X,C}$ denote the set of positive waveform ranks that occur with nonzero probability across these designs under the random-symbol model of Section~II-A.} Since the GLRT threshold depends on realized rank, \textcolor{black}{define the smallest required NCP across the admissible Mode-C designs as}
\begin{equation}
\textcolor{black}{\Lambda_{\mathrm{lo}}}\triangleq
\min_{d\in\mathcal D_{X,C}}\Lambda_{\min}(d).
\label{eq:joint_mode_c_rank_threshold}
\end{equation}
We take $\mathcal D_{X,C}$ to be nonempty and $\textcolor{black}{\Lambda_{\mathrm{lo}}}>0$, as required for the nontrivial detection targets considered here. Let $d_{I,C}^{\max}$ denote the largest rank of the normalized Mode-C clutter covariance \textcolor{black}{over $\Theta_C^+(\mathbf r)$:}
\begin{equation}
d_{I,C}^{\max}\triangleq
\sup_{\theta\in\Theta_C^{+}(\mathbf r)}
\operatorname{rank}\!\left(
\mathbf H_I\mathbf R_x(\theta)\mathbf H_I^H\right).
\label{eq:joint_max_mode_c_clutter_rank}
\end{equation}
For a candidate hybrid design, let $\mathbf W_{\mathcal A,H}$ denote the matrix of its active transmit beams, as in Section~IV-A.

\begin{proposition}[\textcolor{black}{Sufficient target--clutter condition for structural necessity}]
\label{prop:structural_certificate}
Fix the total-user rates and the communication and detection-reliability targets.

\textcolor{black}{\emph{1) Mode-C infeasibility:} Suppose there is a finite} $\kappa_C\ge0$ such that every \textcolor{black}{admissible} Mode-C design obeys
\begin{equation}
\mathbf H_T\mathbf R_x(\theta)\mathbf H_T^H
\preceq\kappa_C\mathbf H_I\mathbf R_x(\theta)\mathbf H_I^H,
\quad\theta\in\Theta_C^+(\mathbf r),
\label{eq:joint_mode_c_covariance_dominance}
\end{equation}
and
\begin{equation}
2L\kappa_C d_{I,C}^{\max}
<(1-\epsilon_s)\textcolor{black}{\Lambda_{\mathrm{lo}}}.
\label{eq:joint_mode_c_reliability_certificate}
\end{equation}
Then every such Mode-C design has
\begin{equation}
p_{\mathrm{out},\infty}^{\mathrm{sen}}(\theta)>\epsilon_s,
\qquad
P_{C,\mathrm{rel}}^{\star,+}(\mathbf r)=+\infty.
\label{eq:joint_mode_c_infeasibility_certificate}
\end{equation}

\textcolor{black}{\emph{2) Mode-H feasibility:} Suppose that a positive-common-rate split admits} a communication-feasible Mode-H design with $\alpha_r>0$ and dedicated sensing beam satisfying
\begin{equation}
\mathbf H_T\mathbf w_r\notin
\operatorname{range}(\mathbf H_I\mathbf W_{\mathcal A,H}),
\label{eq:joint_hybrid_clutter_null_direction}
\end{equation}
Require its realized target return to have nonzero energy in the clutter-null receive subspace with probability one:
\begin{equation}
\Pr\!\left\{
\mathbf\Pi_{\ker[(\mathbf H_I\mathbf W_{\mathcal A,H})^H]}
\mathbf H_T\mathbf X_0=\mathbf0\mid\theta
\right\}=0,
\label{eq:joint_hybrid_nondegenerate_block}
\end{equation}
Under these conditions, $p_{\mathrm{out},\infty}^{\mathrm{sen}}(\theta)=0$ for that design and $P_{H,\mathrm{rel}}^{\star,+}(\mathbf r)<+\infty$. \textcolor{black}{If the conditions in both parts hold, the dedicated sensing stream is structurally necessary.} Condition~\eqref{eq:joint_hybrid_nondegenerate_block} holds, in particular, for independent absolutely continuous active symbols whenever~\eqref{eq:joint_hybrid_clutter_null_direction} holds.
\end{proposition}
\noindent\emph{Proof.} Appendix~D.

\textcolor{black}{Condition~\eqref{eq:joint_mode_c_covariance_dominance} confines the target return to the clutter subspace for every admissible Mode-C design, while~\eqref{eq:joint_mode_c_reliability_certificate} ensures that the sensing-outage floor exceeds the prescribed tolerance. Consequently, increasing transmit power cannot make Mode C jointly feasible. For Mode H, condition~\eqref{eq:joint_hybrid_clutter_null_direction} ensures that the dedicated sensing beam produces a target-return component outside the clutter subspace generated by all active transmit beams. Condition~\eqref{eq:joint_hybrid_nondegenerate_block} ensures that the realized target return has a nonzero component in the clutter-null receive subspace with probability one over the transmitted symbol blocks, yielding a zero sensing-outage floor. Since the Mode-H design satisfies communication reliability at finite power, both reliability requirements can be met at a sufficiently large finite transmit power.}

\subsection{Finite-Budget Feasibility}
\label{subsec:joint_finite_budget}

Structural necessity excludes Mode C at every finite power. A hardware constraint $P\le P_{\max}$ gives a different comparison. Since both outage probabilities are nonincreasing in $P$, testing a fixed design at $P_{\max}$ is sufficient for feasibility anywhere within the budget.

For fixed total-user rates $\mathbf r$, let $\mathcal F_{m,\mathrm{rel}}^+(P_{\max};\mathbf r)$ denote the set of mode-$m$ designs, over \textcolor{black}{admissible} positive-common-rate splits, satisfying both reliability targets at the budget:
\begin{equation}
\begin{aligned}
\mathcal F_{m,\mathrm{rel}}^+(P_{\max};\mathbf r)
\triangleq\bigcup_{\mathbf r_c^{\mathrm{sh}}\in\mathcal A_{\mathrm{split}}^+(\mathbf r)}
\bigl\{\theta\in\Theta_m\bigl(\mathbf r_{\mathrm{str}}(\mathbf r_c^{\mathrm{sh}})\bigr):\\
\qquad p_{\mathrm{out,wu}}^{\mathrm{comm}}(P_{\max},\theta)\le\epsilon_u,\quad
p_{\mathrm{out}}^{\mathrm{sen}}(P_{\max},\theta)\le\epsilon_s\bigr\}.
\end{aligned}
\label{eq:joint_budget_feasible_set}
\end{equation}
For a fixed stream-rate tuple, the union over splits is omitted.

\begin{corollary}[Finite-budget sensing-stream necessity]
\label{cor:budget_structural_necessity}
At fixed total-user rates, a dedicated sensing stream is necessary within the power budget $P_{\max}$ if and only if
\begin{equation}
\mathcal F_{C,\mathrm{rel}}^+(P_{\max};\mathbf r)=\varnothing,
\qquad
\mathcal F_{H,\mathrm{rel}}^+(P_{\max};\mathbf r)\ne\varnothing.
\label{eq:joint_budget_necessity_exact}
\end{equation}
If the relevant mode-level minimum critical powers are attained, this is equivalently
\begin{equation}
P_{C,\mathrm{rel}}^{\star,+}(\mathbf r)>P_{\max},
\qquad
P_{H,\mathrm{rel}}^{\star,+}(\mathbf r)\le P_{\max}.
\label{eq:joint_budget_necessity_threshold}
\end{equation}
\end{corollary}
\noindent\emph{Proof.} Appendix~D.

\textcolor{black}{Even when both signaling modes are feasible at finite power, a dedicated sensing stream may be necessary under a prescribed power budget if no Mode-C design meets both reliability requirements within that budget, whereas a Mode-H design does. Structural necessity, in contrast, excludes Mode-C feasibility at every finite transmit power.}

\section{Numerical Results}\label{sec:numerical_results}

We evaluate the feasibility results using Monte Carlo trials and rank-calibrated finite-CPI detection.

Unless stated otherwise, Table~\ref{tab:numerical_parameters_final} applies, with powers normalized by $\sigma_n^2$ and homogeneous-user parameters $\tau^2$, $\rho_c$, $\rho_r$, and $r_p$. The clutter-coupling parameter is $\kappa_I$. We enforce $p_{\rm out,wu}^{\rm comm}\le0.05/K$ and $p_{\rm out}^{\rm sen}\le0.05$ with $P_{\rm FA}^{\max}=10^{-3}$. 

The rank-four reference target and clutter operators are normalized against $\mathbf I_{N_t}/N_t$. \textcolor{black}{The structured signaling family uses} the principal eigenvector $\mathbf u_{\rm sen}$ of its sensing score matrix and the CSIT-based max--min direction $\mathbf u_{\rm com}=\arg\max_{\|\mathbf u\|=1}\min_k|\widehat{\mathbf h}_k^H\mathbf u|^2$ \cite{Sidiropoulos2006Multicast}; the common beam is given by \eqref{eq:rzf_common_beam_mix}, and private beams use RZF.

For the all-private numerical baseline, set $r_c=\alpha_c=0$ and decode no common codeword. With an optional dedicated sensing stream, define the private-only (PO) SINR of user $k$ by
\begin{equation}
\gamma_{p,k}^{\rm PO}
=
\frac{P_{p,k}|\mathbf h_k^H\mathbf w_{p,k}|^2}
{\sum_{j\ne k}P_{p,j}|\mathbf h_k^H\mathbf w_{p,j}|^2
+\rho_{r,k}P_r|\mathbf h_k^H\mathbf w_r|^2+\sigma_n^2}
\label{eq:private_only_sinr}
\end{equation}
The private-only receiver meets the rate $r_k$ when $\gamma_{p,k}^{\rm PO}\ge2^{r_k}-1$. The ``signal-dependent-clutter (SDC)-unaware, true-SDC'' baseline selects its design with the signal-dependent term $\mathbf H_I\mathbf R_x\mathbf H_I^H$ omitted from the design-stage sensing covariance and then evaluates the selected design under the true covariance \eqref{eq:disturbance_covariance}.

\begin{table}[!t]
\caption{Reference numerical parameters used unless otherwise stated.}
\label{tab:numerical_parameters_final}
\centering
\begin{tabular}{lll}
\toprule
Parameter & Symbol & Value\\
\midrule
Transmit/radar antennas & $(N_t,N_r)$ & $(16,8)$\\
Users and CPI length & $(K,L)$ & $(4,64)$\\
CSIT error variance & $\tau^2$ & $0.05$\\
Noise powers & $(\sigma_n^2,\sigma_r^2)$ & $(1,1)$\\
Reference common/private rates & $(r_c,r_p)$ & $(0.5,1.5)$ \textcolor{black}{bpcu}\\
Worst-user outage target & $\epsilon_u$ & $0.05/K$\\
Sensing-outage target & $\epsilon_s$ & $0.05$\\
Cancellation residuals & $(\rho_c,\rho_r)$ & $(10^{-2},1)$\\
False-alarm / detection targets & $(P_{\rm FA}^{\max},P_D^{\min})$ & $(10^{-3},0.90)$\\
Reference clutter coupling & $\kappa_I$ & $-10$ dB\\
Reference beam parameters & $(\mu,\eta)$ & $(0.5,10^{-1})$\\
Power budget & $P_{\max}$ & $30$ dB\\
\bottomrule
\end{tabular}
\end{table}


\subsection{Validation of Analytical Evaluators}

\begin{figure*}[!t]
\centering
\includegraphics[width=0.75\linewidth]{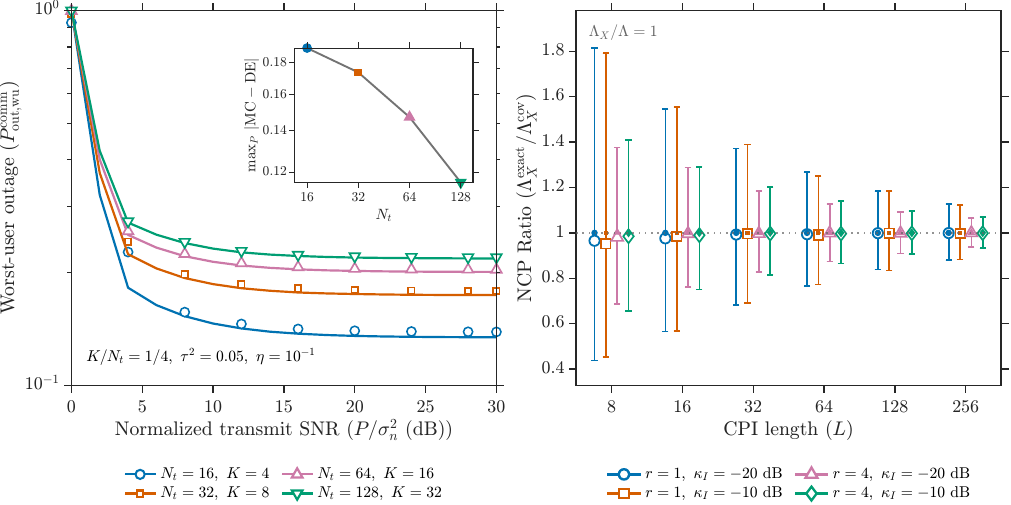}
\caption{Numerical evaluator checks. (a) Worst-user full-decoding outage versus SNR at $K/N_t=1/4$: RZF-DE curves and Monte Carlo (MC) markers; inset: $\max_P|\mathrm{MC}-\mathrm{DE}|$ versus $N_t$. (b) Finite-CPI NCP relative to the covariance NCP: Gaussian medians and $95\%$ block intervals (open), quadrature phase-shift keying (QPSK) medians (filled), and unity (dotted).}
\label{fig:evaluator_validation}
\end{figure*}

Figure~\ref{fig:evaluator_validation}(a) checks the RZF deterministic-equivalent outage evaluator. It uses $\alpha_c=0.45$, $\alpha_r=0.10$, $\mu=0.5$, $\rho_c=10^{-2}$, $\rho_r=0.3$, $\tau^2=0.05$, and $\eta=10^{-1}$ at fixed load $K/N_t=1/4$. Proposition~\ref{prop:rzf_private_layer} approximates only private-layer terms. Each point uses at least $2\times10^5$ channel-error realizations, increasing to $6\times10^5$ where needed. The MC--DE outage gap decreases with system dimension. The inset reports the maximum gap over the power sweep; the mode-feasibility results below use independent Monte Carlo certification rather than relying on the DE.

Panel (b) compares finite-block NCPs with the covariance mean across rank, clutter, CPI length, and symbol distributions, using $5000$ accepted blocks per case. Medians and intervals reveal the finite-block dispersion around the mean established in Proposition~\ref{prop:sensing_covariance_mean_ncp}. The finite-block dispersion decreases as $L$ increases, and detector-calibration checks reproduce the prescribed false-alarm and detection targets.

\subsection{Separate Communication and Sensing Critical-Power Mechanisms}

\begin{figure*}[!t]
\centering
\includegraphics[width=0.75\linewidth]{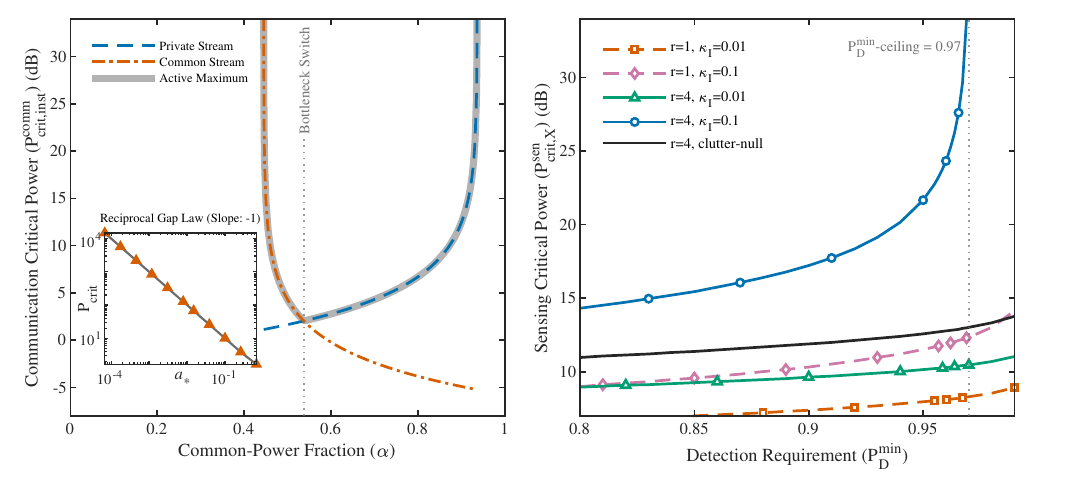}
\caption{Communication and sensing critical-power behavior. (a) Common- and private-decoding critical-power requirements versus common-power fraction; their maximum is the communication critical power. (b) Rank-conditioned sensing critical power for clutter-coupled and target-bearing clutter-null covariance directions; vertical boundaries denote finite sensing ceilings.}
\label{fig:critical_behavior}
\end{figure*}

Figure~\ref{fig:critical_behavior} shows the two distinct critical-power mechanisms. In panel (a), Theorem~\ref{thm:communication_criticality} gives finite communication critical power only for $0.445<\alpha_c<0.936$. Near the lower boundary, insufficient common-stream power makes common decoding active; near the upper boundary, residual common-stream interference and reduced private power make private decoding active. The two decoding requirements are equal at $\alpha_c=0.537$, where the communication critical power is $2.07$ dB. The inset verifies the reciprocal growth implied directly by \eqref{eq:comm_instantaneous_critical_power} as a decoding margin approaches zero.

Panel (b) shows the sensing counterpart from Theorem~\ref{thm:sensing_critical_power}. The rank-four high-clutter direction requires $17.22$ dB at $P_D^{\min}=0.90$ and $34.01$ dB at $0.969$, with no finite solution at or above its $0.97$ detection ceiling. A target-bearing clutter-null direction has no finite ceiling and remains feasible at $P_D^{\min}=0.99$, requiring $13.77$ dB. Eigenmode and direct calculations agree within $0.017$ dB. The communication margin and clutter-limited sensing ceiling produce the two critical-power divergences.

\subsection{Joint Feasibility and Limiting Mechanisms}

\begin{figure*}[!t]
\centering
\includegraphics[width=0.75\linewidth]{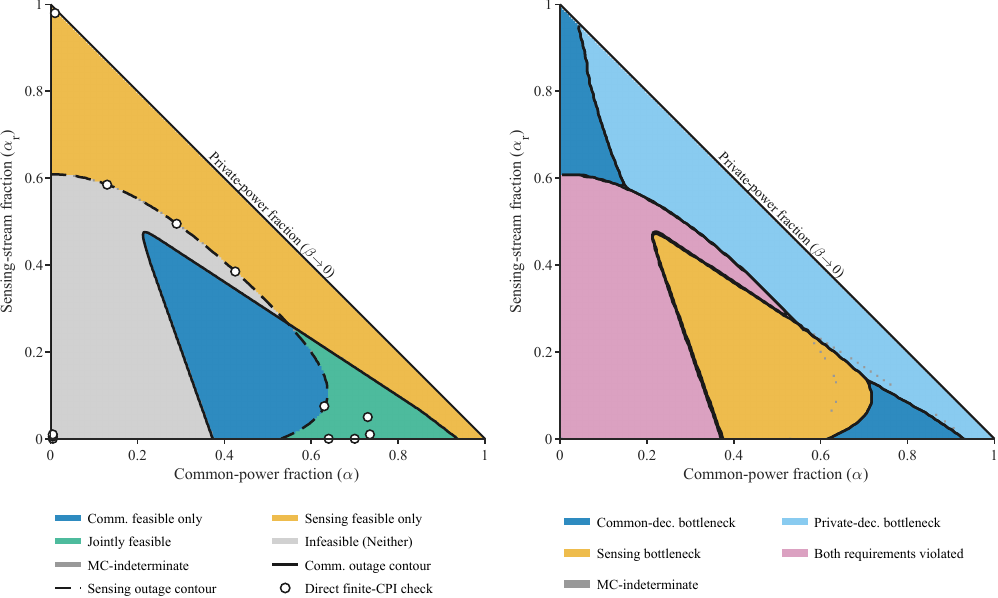}
\caption{Finite-CPI joint-outage atlas at $P=15$ dB with symmetric private powers. (a) Feasible allocations with communication and sensing outage contours; gray cells are confidence-indeterminate and open circles are independent CPI checks. (b) Active communication, sensing, and simultaneous-outage bottlenecks. The edge $\alpha_r=0$ excludes the dedicated sensing stream.}
\label{fig:joint_atlas}
\end{figure*}

Figure~\ref{fig:joint_atlas} plots joint reliability over $(\alpha_c,\alpha_r)$ at $P=15$ dB, $\kappa_I=18$ dB, $\rho_r=0.3$, $\mu=0.5$, and $\eta=10^{-1}$, with symmetric private powers and finite-CPI sensing outage.

Communication and sensing reliability regions overlap only partially. Since the feasible region reaches $\alpha_r=0$, this scene does not require a dedicated sensing stream.  Panel~(b) identifies the active bottleneck: common decoding, private decoding, sensing, or simultaneous failure. Independent finite-CPI checks confirm the resolved classifications.

\subsection{\textcolor{black}{Signaling-Family Feasibility Transition}}

\begin{figure}[t]
\centering
\includegraphics[width=0.75\columnwidth]{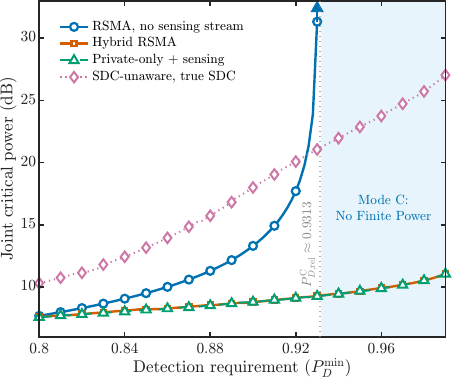}
\caption{Joint critical power versus $P_D^{\min}$ at $r_k=1.625$ \textcolor{black}{bpcu} and $\epsilon_s=0.05$. Curves are independently certified search outcomes. The vertical line at $P_{D,{\rm rel}}^{\rm C}\approx0.9313$ marks the rank-uniform Mode-C infeasibility threshold; \textcolor{black}{certified Mode-H designs remain feasible at the evaluated targets above it.}}
\label{fig:architectural_necessity}
\end{figure}

Figure~\ref{fig:architectural_necessity} evaluates \textcolor{black}{the feasibility characterization in Theorem~\ref{thm:joint_criticality}} at
\begin{equation}
r_k=1.625\ \text{\textcolor{black}{bpcu}},
\qquad k=1,\ldots,K.
\end{equation}
The experiment uses a four-dimensional Mode-C transmit-beam span $\mathcal G_{\rm C}$ with
\begin{equation}
\mathbf H_T\mathbf v
=
\sqrt{\zeta}\,\mathbf H_I\mathbf v,
\qquad
\forall\,\mathbf v\in\mathcal G_{\rm C},\quad \zeta>0.
\label{eq:numerical_exact_noDS_coupling}
\end{equation}
Here $\mathcal G_{\rm C}=\operatorname{range}(\widehat{\mathbf H})$ contains all Mode-C beam directions, and the constructed $\mathbf H_I$ is injective on this four-dimensional span. This restriction isolates the sensing-stream effect within \textcolor{black}{the admissible signaling family}. 

The proportional coupling coefficient $\zeta$ is
calibrated to produce a reliability transition within
the detection-probability range under study. Let
$\Lambda_{\min}(d;p)$ denote the required NCP for
waveform rank $d$ and detection requirement $p$,
with the prescribed false-alarm probability.
Let $q_{\epsilon_s}$ denote the $\epsilon_s$-quantile
of the $\operatorname{Gamma}(4L,1)$ distribution.
We set
\begin{equation}
    \zeta =
    \frac{0.98\Lambda_{\min}(4;0.94)}
    {2q_{\epsilon_s}}.
    \label{eq:coupling_calibration}
\end{equation}
The target gain along the dedicated sensing direction
is chosen such that
\begin{equation}
    \|\mathbf{H}_T\mathbf{w}_r\|^2
    =
    \frac{1.15\Lambda_{\min}(5;0.99)}
    {2L P_{\max}(0.02)}.
    \label{eq:null_gain_calibration}
\end{equation}
This controlled construction permits the comparison
of finite-budget and structural feasibility within
the same sensing scene.

For the independent and identically distributed (i.i.d.) Gaussian finite-CPI symbols used in this experiment, a rank-$d$ Mode-C block therefore has the exact high-power law
\begin{equation}
\Lambda_{X,\infty}^{\rm C}
\overset{d}{=}2\zeta Z_d,
\qquad
Z_d\sim{\rm Gamma}(Ld,1).
\label{eq:numerical_noDS_rank_reliability}
\end{equation}
Hence the high-power sensing success probability of any Mode-C design is bounded above by $\max_{1\le d\le4}\Pr\{2\zeta Z_d\ge\Lambda_{\min}(d)\}$. This rank-uniform bound crosses $1-\epsilon_s=0.95$ at $P_D^{\min}\approx0.9313$. Above this threshold, every Mode-C design has a sensing-outage floor larger than $\epsilon_s$, irrespective of the positive-common-rate split or asymmetric private-power allocation. Mode H instead activates a beam with $\mathbf H_I\mathbf w_r=\mathbf0$ and $\mathbf H_T\mathbf w_r\neq\mathbf0$. \textcolor{black}{For Gaussian signaling, the zero sensing-outage floor follows if $\mathbf H_T\mathbf w_r\notin\operatorname{range}(\mathbf H_I\mathbf W_{\mathcal A,H})$, as in~\eqref{eq:joint_hybrid_clutter_null_direction}. Transmit-side clutter nulling alone does not establish this condition; the finite-power hybrid feasibility reported below is established by numerical certification.}

The finite-power curves resolve the transition. At \(P_D^{\min}=0.90\), the certified search outcomes for Mode C and Mode H are 13.32 and 8.81 dB, respectively. At \(P_D^{\min}=0.930\), the Mode-C search outcome rises to 31.32 dB, exceeding the 30 dB hardware budget, while Mode H is certified at 9.30 dB. Above the analytical Mode-C exclusion threshold, the hybrid design remains feasible and requires 11.09 dB at \(P_D^{\min}=0.99\). \textcolor{black}{The curves distinguish search-level budget separation from structural necessity supported by analytical Mode-C exclusion and numerical certification of Mode-H feasibility.}

For the positive-common-rate RSMA modes, common-rate shares are profiled over $\mathcal A_{\rm split}^{+}(\mathbf r)$ and the search varies common/sensing power, asymmetric private powers, common-beam mixing, and RZF regularization. Covariance quantities guide candidate discovery, but selected designs are locked before certification. Communication uses the independent $2000/8000/30000$ discovery/selection/certification channel banks, while the final sensing requirement is certified from $20000$ independent Gaussian CPI draws using the realized block rank and a Wilson upper bound on $p_{\rm out}^{\rm sen}$.

The private-only-plus-sensing baseline closely tracks hybrid RSMA, identifying the additional sensing direction as the principal gain in this scene. The SDC-unaware baseline increasingly underestimates the required power when its selected design is evaluated under the true signal-dependent disturbance model.

\subsection{Supporting Search and Robustness Checks}

We next test asymmetric private-power allocation and sensitivity to CSIT errors and sensing-stream cancellation.

\paragraph{Asymmetric private-power search.}
\begin{figure}[t]
\centering
\includegraphics[width=0.75\columnwidth]{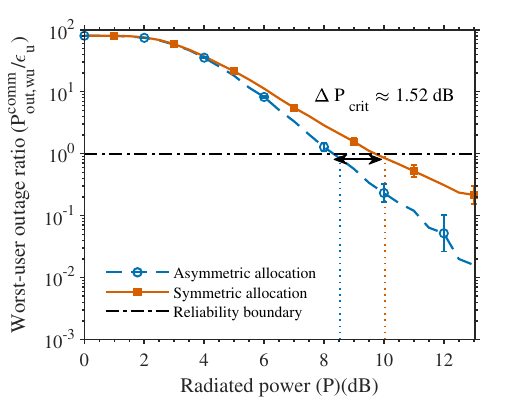}
\caption{Worst-user communication-outage envelopes with symmetric and optimized asymmetric private-power allocation for $\alpha_r=0$. Critical powers: $10.04$ and $8.52$ dB.}
\label{fig:private_power_envelope}
\end{figure}

For the fixed-beam realization in Fig.~\ref{fig:private_power_envelope}, asymmetric private-power allocation lowers the communication critical power from $10.04$ to $8.52$ dB. The search uses $3500$ global candidates, local refinement ($30$ seeds, $35$ perturbations per seed), and independent $8000$- and $20000$-trial validation banks. This 1.52 dB reduction motivates asymmetric allocation.

\paragraph{CSIT uncertainty and sensing-stream cancellation.}
\begin{figure}[t]
\centering
\includegraphics[width=0.75\columnwidth]{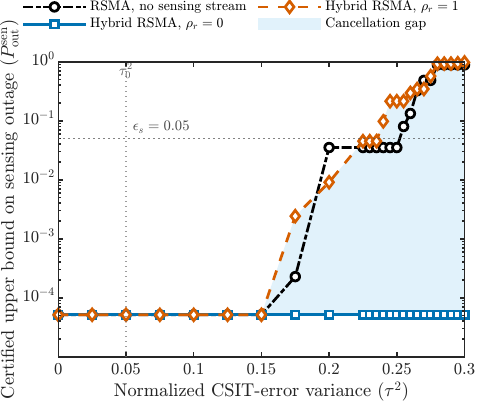}
\caption{Robustness to CSIT uncertainty and sensing-stream cancellation at $P=30$ dB. For each $\tau^2$ and signaling case, the ordinate is an independently certified one-sided upper confidence bound on the finite-CPI sensing-outage probability of a locked design satisfying the worst-user communication-outage requirement. The horizontal line marks $\epsilon_s=0.05$; shading compares perfect ($\rho_r=0$) and no ($\rho_r=1$) sensing-stream cancellation.}
\label{fig:csit_cancellation_robustness}
\end{figure}

Figure~\ref{fig:csit_cancellation_robustness} tests CSIT uncertainty and sensing-stream cancellation using independently certified finite-CPI sensing outages. Each plotted bound uses $2\times10^5$ independent Gaussian-CPI draws and one-sided Wilson limits with a Bonferroni correction giving simultaneous $95\%$ confidence across the $3|\mathcal T|$ cases, where $\mathcal T$ is the CSIT-error grid. With perfect sensing-stream cancellation ($\rho_r=0$), hybrid RSMA remains reliability-certified throughout the entire $\tau^2$ sweep. Without cancellation (\(\rho_r=1\)), the hybrid's upper confidence bound crosses the target at $\tau^2\in(0.235,0.240)$, before Mode C at $\tau^2\in(0.250,0.255)$. For \(0.255\leq\tau^2\leq0.30\), only hybrid RSMA with perfect sensing-stream cancellation remains certified to meet both reliability requirements among the evaluated designs.

\section{Conclusion}
\label{sec:conclusion}
This work characterized finite-power joint feasibility of RSMA-enabled ISAC under imperfect SIC and covariance-coupled signal-dependent clutter. On the communication side, full decoding imposes lower and upper received-power requirements: insufficient private power prevents private decoding, whereas excessive private power prevents common decoding, with residual common-stream interference further tightening the feasible power split. This yields a receiver-level rate condition, an exact fixed-design critical power, and a high-power outage floor. On the sensing side, target energy in clutter-coupled directions approaches a finite NCP ceiling, whereas target-bearing clutter-null components retain unbounded growth; the sensing critical power therefore diverges as the detection requirement approaches a finite ceiling.

For a fixed signaling design, the joint reliability critical power is the larger communication- or sensing-outage requirement. Over \textcolor{black}{the admissible RSMA signaling families with positive common rates}, Theorem~\ref{thm:joint_criticality} characterizes finite-power reliability through the high-power finite-CPI sensing success probability among communication-feasible designs, including the equality-boundary condition. Proposition~\ref{prop:structural_certificate} gives a \textcolor{black}{sufficient} target--clutter \textcolor{black}{condition} under which every mode-C design has a sensing-outage floor above target while a communication-feasible hybrid design has zero sensing-outage floor. Within these signaling families, a dedicated sensing stream can therefore change the system from infeasible at every finite power to feasible; \textcolor{black}{this structural necessity} is distinct from finite-budget necessity under $P_{\max}$.

The covariance NCP remains useful as the conditional mean finite-CPI NCP and as a tractable design surrogate, while operational sensing reliability is governed by the distribution of the realized block NCP and its rank-calibrated threshold. 

\appendices

\section{Communication Proofs}
\label{app:comm_proofs}
For Lemma~\ref{lem:two_sided_interval}, all SINR denominators are strictly positive because $\sigma_n^2>0$. Multiplying the common-decoding inequality by its denominator gives
\begin{equation}
S_{p,k}\le \frac{S_{c,k}}{\gamma_c^{\rm th}}-I_k-\sigma_n^2=U_k,
\end{equation}
while multiplying the private-decoding inequality gives
\begin{equation}
S_{p,k}\ge \gamma_{p,k}^{\rm th}(I_k+\rho_{c,k}S_{c,k}+\sigma_n^2)=L_k.
\end{equation}
Thus the interval representation is equivalent to the two original SINR constraints, including equality. Subtracting the endpoints yields \eqref{eq:comm_interval_nonempty}. Since $I_k+\sigma_n^2>0$, the interval cannot be nonempty when $1/\gamma_c^{\rm th}-\rho_{c,k}\gamma_{p,k}^{\rm th}\le0$, proving the receiver-level product condition \eqref{eq:sic_rate_product_condition}. When $1/\gamma_c^{\rm th}-\rho_{c,k}\gamma_{p,k}^{\rm th}>0$, nonemptiness additionally requires the realized common received power to satisfy \eqref{eq:comm_interval_nonempty}; hence the receiver-level product condition is necessary but not by itself sufficient for a particular realization.

Substituting $P_c=\alpha_c P$, $P_r=\alpha_rP$, and $P_{p,j}=\beta_jP$ into \eqref{eq:comm_lower_margin}--\eqref{eq:comm_upper_margin} gives $m_k^{\rm L}=Pa_k^{\rm L}-\gamma_{p,k}^{\rm th}\sigma_n^2$ and $m_k^{\rm U}=Pa_k^{\rm U}-\sigma_n^2$. If a required coefficient is nonpositive, its margin is strictly negative for every finite $P$, so the fixed normalized allocation is infeasible. If all required coefficients are positive, solving each affine inequality for $P$ gives the two branch thresholds in Theorem~\ref{thm:communication_criticality}; their maximum over all required users is necessary and sufficient, which proves \eqref{eq:comm_instantaneous_critical_power}. The same expression shows directly that any branch diverges as its corresponding positive coefficient approaches zero.

For $k\in\mathcal K_p$, both margins are required; for a common-decoding user with zero private rate, only the upper margin remains. The support convention prevents a zero-power stream from satisfying a positive-rate requirement. Equality at the critical power is feasible because the rate inequalities are non-strict. An endpoint induced by $r_{c,k}^{\mathrm{sh}}=r_k$ is therefore handled by removing user $k$ from $\mathcal K_p$, whereas the all-private $r_c=0$ endpoint has no common codeword and uses its separately defined private-only receiver rather than the positive-common-rate formulas.

\section{RZF Deterministic-Equivalent Derivation}
\label{app:rzf_proofs}

\label{app:rzf_proof_detail}
\subsection{\textcolor{black}{Proof of Lemma~\ref{lem:rzf_gain_leakage}}}
\begin{IEEEproof}

The derivation uses standard leave-one-out resolvents, rank-one perturbations, trace lemmas, and Gaussian quadratic-form concentration \cite{Hachem2007DetEq,CouilletDebbah2011RMT,TulinoVerdu2004RMT,Wagner2012RZF}.

Let \(\widehat{\mathbf{H}}_{-k}\) denote the estimated-channel matrix with column \(k\) removed and define the leave-one-out resolvent
\begin{equation}
\mathbf{Q}_{\eta,-k}
\triangleq
\left(
\frac{1}{N_t}\widehat{\mathbf{H}}_{-k}\widehat{\mathbf{H}}_{-k}^H
+
\eta\mathbf{I}_{N_t}
\right)^{-1}.
\label{eq:rzf_leave_one_out_resolvent}
\end{equation}
Set
\begin{equation}
t_k
\triangleq
\frac{1}{N_t}\widehat{\mathbf{h}}_k^H\mathbf{Q}_{\eta,-k}\widehat{\mathbf{h}}_k,
\qquad
u_k
\triangleq
\frac{1}{N_t}\widehat{\mathbf{h}}_k^H\mathbf{Q}_{\eta,-k}^2\widehat{\mathbf{h}}_k.
\label{eq:leave_one_out_quadratic_forms}
\end{equation}
For fixed \(\eta>0\), the resolvents are uniformly bounded in spectral norm. The Gaussian trace lemma and the rank-one perturbation property therefore give \cite{Hachem2007DetEq,CouilletDebbah2011RMT}
\begin{equation}
t_k\xrightarrow{\rm a.s.}m_\eta,
\qquad
u_k\xrightarrow{\rm a.s.}q_\eta.
\label{eq:leave_one_out_limits}
\end{equation}
By the Sherman--Morrison identity \cite{CouilletDebbah2011RMT},
\begin{equation}
\mathbf{Q}_\eta\widehat{\mathbf{h}}_k
=
\frac{\mathbf{Q}_{\eta,-k}\widehat{\mathbf{h}}_k}{1+t_k},
\label{eq:sherman_morrison_rzf_column}
\end{equation}
and hence
\begin{equation}
\|\mathbf{Q}_\eta\widehat{\mathbf{h}}_k\|^2
=
\frac{N_tu_k}{(1+t_k)^2},
\qquad
\widehat{\mathbf{h}}_k^H\mathbf{Q}_\eta\widehat{\mathbf{h}}_k
=
\frac{N_tt_k}{1+t_k}.
\label{eq:rzf_column_norm_and_gain}
\end{equation}
Using the unit-norm definition in \eqref{eq:rzf_normalized_beam},
\begin{equation}
\frac{1}{N_t}
\left|\widehat{\mathbf{h}}_k^H\mathbf{w}_{p,k}^{\rm RZF}\right|^2
=
\frac{t_k^2}{u_k}
\xrightarrow{\rm a.s.}
\frac{m_\eta^2}{q_\eta}
=
a_{\rm rzf}(\eta).
\label{eq:estimated_desired_gain_de}
\end{equation}

We next establish the aggregate estimated-channel leakage. Define
\begin{equation}
d_{j,N_t}
\triangleq
\frac{1}{N_t}\|\mathbf{Q}_\eta\widehat{\mathbf{h}}_j\|^2,
\qquad
\mathbf{A}_{N_t}
\triangleq
\sum_{j=1}^{K}
\mathbf{w}_{p,j}^{\rm RZF}(\mathbf{w}_{p,j}^{\rm RZF})^H.
\label{eq:rzf_column_norm_and_frame_operator}
\end{equation}
Under the Gaussian assumptions, standard resolvent concentration together with a union bound over \(K=O(N_t)\) columns yields \cite{Hachem2007DetEq,CouilletDebbah2011RMT,Wagner2012RZF}
\begin{equation}
\max_{1\leq j\leq K}
\left|
 d_{j,N_t}-\frac{q_\eta}{(1+m_\eta)^2}
\right|
\xrightarrow{\rm a.s.}0.
\label{eq:uniform_rzf_column_norm}
\end{equation}
Since the limiting denominator in \eqref{eq:uniform_rzf_column_norm} is strictly positive for fixed \(\eta>0\),
\begin{equation}
\left\|
\mathbf{A}_{N_t}
-
\frac{(1+m_\eta)^2}{q_\eta}
\mathbf{Q}_\eta
\left(
\frac{1}{N_t}\widehat{\mathbf{H}}\widehat{\mathbf{H}}^H
\right)
\mathbf{Q}_\eta
\right\|
\xrightarrow{\rm a.s.}0.
\label{eq:rzf_frame_operator_equivalent}
\end{equation}
Using
\begin{equation}
\mathbf{Q}_\eta
\left(
\frac{1}{N_t}\widehat{\mathbf{H}}\widehat{\mathbf{H}}^H
\right)
\mathbf{Q}_\eta
=
\mathbf{Q}_\eta-\eta\mathbf{Q}_\eta^2,
\label{eq:resolvent_leakage_identity}
\end{equation}
together with \eqref{eq:sherman_morrison_rzf_column}--\eqref{eq:rzf_column_norm_and_gain}, gives
\begin{align}
\frac{1}{N_t}
\widehat{\mathbf{h}}_k^H\mathbf{A}_{N_t}\widehat{\mathbf{h}}_k
&\xrightarrow{\rm a.s.}
\frac{(1+m_\eta)^2}{q_\eta}
\left(
\frac{m_\eta}{1+m_\eta}
-
\frac{\eta q_\eta}{(1+m_\eta)^2}
\right)
\nonumber\\
&=
\frac{m_\eta(1+m_\eta)}{q_\eta}-\eta.
\label{eq:total_estimated_rzf_frame_gain}
\end{align}
Subtracting the intended-column contribution in \eqref{eq:estimated_desired_gain_de} therefore yields
\begin{equation}
\frac{1}{N_t}
\sum_{j\neq k}
\left|\widehat{\mathbf{h}}_k^H\mathbf{w}_{p,j}^{\rm RZF}\right|^2
\xrightarrow{\rm a.s.}
\frac{m_\eta}{q_\eta}-\eta
=
b_{\rm rzf}(\eta).
\label{eq:estimated_leakage_gain_de}
\end{equation}
This derivation makes explicit both the column normalization and the exclusion of the intended beam.

\end{IEEEproof}

\subsection{\textcolor{black}{Proof of Proposition~\ref{prop:rzf_private_layer}}}
\begin{IEEEproof}
\textcolor{black}{It remains to incorporate the actual CSIT error.} Write \(s_k\triangleq1-\tau_k^2\). For the desired term,
\begin{align}
\frac{P_{\rm p}^{\rm tot}}{K}
|\mathbf{h}_k^H\mathbf{w}_{p,k}^{\rm RZF}|^2
=
\frac{P_{\rm p}^{\rm tot}}{K}
\Big(&
s_k|\widehat{\mathbf{h}}_k^H\mathbf{w}_{p,k}^{\rm RZF}|^2
+|\mathbf{e}_k^H\mathbf{w}_{p,k}^{\rm RZF}|^2
\nonumber\\
&+2\sqrt{s_k}\,\Re\{(\widehat{\mathbf{h}}_k^H\mathbf{w}_{p,k}^{\rm RZF})^*
\mathbf{e}_k^H\mathbf{w}_{p,k}^{\rm RZF}\}
\Big).
\label{eq:actual_desired_gain_expansion}
\end{align}
Conditioned on \(\widehat{\mathbf{H}}\), the error vector is independent of the beam and has covariance \(\tau_k^2\mathbf{I}_{N_t}\). Gaussian concentration therefore gives \cite{CouilletDebbah2011RMT,TulinoVerdu2004RMT}
\begin{equation}
\frac{1}{K}|\mathbf{e}_k^H\mathbf{w}_{p,k}^{\rm RZF}|^2
\xrightarrow{\rm a.s.}0,
\qquad
\frac{1}{K}
(\widehat{\mathbf{h}}_k^H\mathbf{w}_{p,k}^{\rm RZF})^*
\mathbf{e}_k^H\mathbf{w}_{p,k}^{\rm RZF}
\xrightarrow{\rm a.s.}0.
\label{eq:desired_error_terms_vanish}
\end{equation}
Combining \eqref{eq:estimated_desired_gain_de}, \eqref{eq:actual_desired_gain_expansion}, and \(N_t/K\rightarrow1/\ell_u\) proves \eqref{eq:rzf_desired_convergence}--\eqref{eq:rzf_desired_de}.

For the aggregate interference, define
\begin{equation}
\mathbf{A}_{-k,N_t}
\triangleq
\sum_{j\neq k}
\mathbf{w}_{p,j}^{\rm RZF}(\mathbf{w}_{p,j}^{\rm RZF})^H.
\label{eq:rzf_interference_frame_operator}
\end{equation}
Equation~\eqref{eq:rzf_frame_operator_equivalent} implies \(\|\mathbf{A}_{-k,N_t}\|=O(1)\) almost surely, while \(\operatorname{tr}(\mathbf{A}_{-k,N_t})=K-1\). The Gaussian quadratic-form trace lemma then gives \cite{CouilletDebbah2011RMT,TulinoVerdu2004RMT}
\begin{equation}
\frac{1}{K}
\left(
\mathbf{e}_k^H\mathbf{A}_{-k,N_t}\mathbf{e}_k
-
\tau_k^2\operatorname{tr}(\mathbf{A}_{-k,N_t})
\right)
\xrightarrow{\rm a.s.}0,
\label{eq:error_quadratic_form_limit}
\end{equation}
and, by the independence of \(\mathbf{e}_k\) and \(\widehat{\mathbf{H}}\),
\begin{equation}
\frac{1}{K}
\widehat{\mathbf{h}}_k^H\mathbf{A}_{-k,N_t}\mathbf{e}_k
\xrightarrow{\rm a.s.}0.
\label{eq:aggregate_estimate_error_cross_term}
\end{equation}
Consequently,
\begin{align}
&\frac{P_{\rm p}^{\rm tot}}{K}
\sum_{j\neq k}|\mathbf{h}_k^H\mathbf{w}_{p,j}^{\rm RZF}|^2
\nonumber\\
&\quad=
P_{\rm p}^{\rm tot}
\left[
 s_k\frac{N_t}{K}
 \left(
 \frac{1}{N_t}
 \widehat{\mathbf{h}}_k^H\mathbf{A}_{-k,N_t}\widehat{\mathbf{h}}_k
 \right)
 +
 \tau_k^2\frac{K-1}{K}
\right]
+o(1)
\nonumber\\
&\quad\xrightarrow{\rm a.s.}
P_{\rm p}^{\rm tot}
\left[
\frac{1-\tau_k^2}{\ell_u}b_{\rm rzf}(\eta)
+
\tau_k^2
\right],
\label{eq:actual_interference_de_completion}
\end{align}
where \eqref{eq:estimated_leakage_gain_de} was used in the final step. This proves \eqref{eq:rzf_interference_convergence}--\eqref{eq:rzf_private_interference_de} and completes the proof.
\end{IEEEproof}

\subsection{Outage Averaging and Distribution-Specific Reductions}
\label{app:rzf_distribution_reductions}
Let $p_{s,k}^{\rm RZF,DE}$ denote the RZF-DE approximation to user $k$'s full-decoding success probability. For $\rho_{c,k}>0$, define the conditional decoding interval
\begin{equation}
\mathcal I_k^{\rm DE}(g)
\triangleq
[A_k+B_kg,\,D_k-E_kg].
\end{equation}
Then
\begin{equation}
\begin{aligned}
p_{s,k}^{\rm RZF,DE}
=
\mathbb E_{g_{r,k}}\!\Big[&
\mathbf 1\{\mathcal I_k^{\rm DE}(g_{r,k})\neq\varnothing\}
\\[-0.25ex]
&\times
\Pr\{c_k\in\mathcal I_k^{\rm DE}(g_{r,k})\mid g_{r,k}\}
\Big].
\end{aligned}
\label{eq:rzf_general_success_expectation}
\end{equation}
When $g_{r,k}$ admits a density and the conditional distribution of $c_k$ given $g_{r,k}=g$ is continuous, write $f_{g_{r,k}}$ for the density and $F_{c_k|g_{r,k}=g}$ for the conditional cumulative distribution function (CDF).
\begin{equation}
\begin{aligned}
p_{s,k}^{\rm RZF,DE}
=
\int_0^\infty\Big[&
F_{c_k|g_{r,k}=g}(D_k-E_kg)
\\[-0.25ex]
&-F_{c_k|g_{r,k}=g}(A_k+B_kg)
\Big]_+f_{g_{r,k}}(g)\,dg,
\end{aligned}
\label{eq:rzf_general_success_integral}
\end{equation}
where $[x]_+\triangleq\max\{x,0\}$. For $\rho_{c,k}=0$,
\begin{equation}
\begin{aligned}
p_{s,k}^{\rm RZF,DE}
=
\mathbb E_{g_{r,k}}\!\Big[&
\mathbf 1\{\rho_{r,k}\alpha_rP\,g_{r,k}\leq M_k^{\rm RZF}\}
\\[-0.25ex]
&\times
\Pr\{c_k\geq A_k+B_kg_{r,k}\mid g_{r,k}\}
\Big].
\end{aligned}
\label{eq:rzf_perfect_sic_success_expectation}
\end{equation}
{\color{black}
The preceding probabilities and expectations use the gain distribution conditioned on the available channel estimates, with this conditioning suppressed in the notation. Under~\eqref{eq:gauss_markov_csit}, the conditional channel mean is $\sqrt{1-\tau_k^2}\,\widehat{\mathbf h}_k$; the common- and sensing-beam projections can therefore be noncentral and correlated. The independent exponential specialization in Lemma~\ref{lem:rzf_closed_form_outage} holds, for example, for an unconditional zero-mean proper Gaussian channel with fixed beams independent of the channel and orthogonal with respect to its covariance (and positive projection variances). For conditional evaluation it holds only when the corresponding conditional projections are zero-mean, independent proper Gaussian variables with positive variances. Otherwise, the general expressions above apply.

For imperfect SIC, the interval is nonempty for $0\leq g\leq g_k^\star$ when $D_k>A_k$ and $B_k+E_k>0$. Substitution of the exponential CDF and density into~\eqref{eq:rzf_general_success_integral} gives
\begin{equation}
\begin{aligned}
p_{s,k}^{\rm RZF,DE}=\frac{1}{\Omega_{r,k}}
\int_0^{g_k^\star}\Big[&e^{-(A_k+B_kg)/\Omega_{c,k}}\\
&-e^{-(D_k-E_kg)/\Omega_{c,k}}\Big]e^{-g/\Omega_{r,k}}\,dg.
\end{aligned}
\end{equation}
Evaluating the two exponential integrals using~\eqref{eq:rzf_Psi_definition} yields~\eqref{eq:rzf_exponential_success_closed_form}. If $D_k\le A_k$, the interval is empty or has zero probability under the continuous gain model. When $B_k+E_k=0$ and $D_k>A_k$, its probability reduces to $e^{-A_k/\Omega_{c,k}}-e^{-D_k/\Omega_{c,k}}$, corresponding to $g_k^\star=+\infty$.

For perfect SIC, the residual common-stream upper bound disappears. When $\rho_{r,k}\alpha_r>0$ and $M_k^{\rm RZF}\ge0$, the sensing gain is restricted to $0\le g\le g_k^\star$. When the sensing gain admits a density and the conditional common gain distribution is continuous,~\eqref{eq:rzf_perfect_sic_success_expectation} becomes
\begin{align}
p_{s,k}^{\rm RZF,DE}
=\int_0^{g_k^\star}\Big[1-&F_{c_k|g_{r,k}=g}(A_k+B_kg)\Big]\nonumber\\
&\times f_{g_{r,k}}(g)\,dg.
\label{eq:rzf_perfect_sic_endpoint_integral}
\end{align}
For independent exponential gains, the integrand is $e^{-A_k/\Omega_{c,k}}e^{-(1/\Omega_{r,k}+B_k/\Omega_{c,k})g}/\Omega_{r,k}$, which integrates to~\eqref{eq:rzf_perfect_sic_closed_form}. If $M_k^{\rm RZF}<0$, the event is infeasible. When $\rho_{r,k}\alpha_r=0$, the general success probability reduces to
\begin{equation}
p_{s,k}^{\rm RZF,DE}=\mathbf1\{M_k^{\rm RZF}\ge0\}\Pr\{c_k\ge A_k\},
\label{eq:rzf_perfect_sic_no_radar_interference}
\end{equation}
which under exponential common gain is~\eqref{eq:rzf_perfect_sic_closed_form} with $g_k^\star=+\infty$ when $M_k^{\rm RZF}\ge0$.
}

\section{Sensing Derivations and Reduced Evaluators}
\label{app:sensing_proofs}

\subsection{Low-Dimensional Common/Radar Covariance Structure}
Decompose
\begin{equation}
\mathbf R_x=\mathbf R_p+\mathbf R_{cr},\qquad
\mathbf R_p=\sum_{j=1}^{K}P_{p,j}\mathbf w_{p,j}\mathbf w_{p,j}^{H},
\label{eq:rx_decomposition}
\end{equation}
with
\begin{equation}
\mathbf R_{cr}=P_c\mathbf w_c(\mu)\mathbf w_c^H(\mu)+P_r\mathbf w_r\mathbf w_r^H.
\label{eq:common_radar_covariance}
\end{equation}
Let $\mathbf W_3=[\mathbf u_{\rm sen},\mathbf u_{\rm com},\mathbf w_r]$ \textcolor{black}{with the phase-aligned directions of~\eqref{eq:rzf_common_beam_mix},}
\[
\mathbf a_c(\mu)=
[\sqrt{1-\mu},\,\textcolor{black}{\sqrt{\mu}},\,0]^T,\qquad
\nu(\mu)=\mathbf a_c^H\mathbf W_3^H\mathbf W_3\mathbf a_c,
\]
and $\mathbf e_r=[0,0,1]^T$. Then
\begin{equation}
\mathbf R_{cr}=\mathbf W_3\mathbf C_3\mathbf W_3^H,\qquad
\mathbf C_3=P\!\left[
\frac{\alpha_c}{\nu(\mu)}\mathbf a_c\mathbf a_c^H+
\alpha_r\mathbf e_r\mathbf e_r^H
\right].
\label{eq:Rcr_W3C3}
\end{equation}
The physical covariance rank is determined by the active beam span, not by this coordinate representation. Substitution into \eqref{eq:disturbance_covariance} gives
\begin{align}
\mathbf R_{\rm IN}&=\mathbf A_p+\mathbf U_3\mathbf C_3\mathbf U_3^H,\nonumber\\
\mathbf A_p&=\sigma_r^2\mathbf R_0+\mathbf H_I\mathbf R_p\mathbf H_I^H,
\quad \mathbf U_3=\mathbf H_I\mathbf W_3.
\label{eq:RIN_low_rank}
\end{align}
with $\mathbf A_p\succ\mathbf0$.

\subsection{Three-Dimensional Evaluation of the NCP}
For fixed $\mathbf R_p$, define
\begin{align}
\mathbf M_A&\triangleq\mathbf U_3^H\mathbf A_p^{-1}\mathbf U_3,&
\mathbf Q_A&\triangleq\mathbf H_T^H\mathbf A_p^{-1}\mathbf H_T,\nonumber\\
\mathbf G_A&\triangleq\mathbf W_3^H\mathbf Q_A\mathbf W_3,&
\mathbf B_A&\triangleq\mathbf U_3^H\mathbf A_p^{-1}\mathbf H_T\mathbf W_3,\nonumber\\
\mathbf Z_A&\triangleq
\mathbf U_3^H\mathbf A_p^{-1}\mathbf H_T\mathbf R_p\mathbf H_T^H
\mathbf A_p^{-1}\mathbf U_3.
\label{eq:3d_aux_definitions}
\end{align}
Woodbury's identity then gives the covariance-level NCP using only a $3\times3$ inverse:
\begin{align}
\Lambda_{\rm 3D}
=
2L\Big[
&\operatorname{tr}(\mathbf Q_A\mathbf R_p)
+\operatorname{tr}(\mathbf C_3\mathbf G_A)
\nonumber\\
&-
\operatorname{tr}\!\left\{
\mathbf C_3(\mathbf I_3+\mathbf M_A\mathbf C_3)^{-1}
(\mathbf Z_A+\mathbf B_A\mathbf C_3\mathbf B_A^H)
\right\}
\Big].
\label{eq:Lambda_3D}
\end{align}
Aligned or lower-dimensional common/sensing subspaces are obtained by replacing $\mathbf W_3$ and $\mathbf C_3$ with the corresponding reduced factors.

\subsection{First-Order Effect of Covariance Changes on Sensing}

The expression in \eqref{eq:Lambda_3D} is useful for evaluating the sensing boundary. To evaluate a covariance perturbation, view the NCP in \eqref{eq:sensing_covariance_ncp_definition} as the function $\Lambda(\mathbf R_x)$ of the physical transmit covariance. Let $\Delta\mathbf{R}_x$ be a Hermitian covariance perturbation. The first-order change in $\Lambda(\mathbf{R}_x)$ is
\begin{equation}
d\Lambda
=
2L\operatorname{tr}\!\left(
\mathbf{G}_{\rm sdc}(\mathbf{R}_x)\Delta\mathbf{R}_x
\right),
\label{eq:dLambda}
\end{equation}
where $\mathbf G_{\rm sdc}$ is the signal-dependent-clutter (SDC) sensing-gradient matrix,
\begin{align}
\mathbf{G}_{\rm sdc}(\mathbf{R}_x)
\triangleq
&
\mathbf{H}_T^{H}
\mathbf{R}_{\rm IN}^{-1}
\mathbf{H}_T
\nonumber\\
&-
\mathbf{H}_I^{H}
\mathbf{R}_{\rm IN}^{-1}
\mathbf{H}_T
\mathbf{R}_x
\mathbf{H}_T^{H}
\mathbf{R}_{\rm IN}^{-1}
\mathbf{H}_I.
\label{eq:G_sdc_definition}
\end{align}
The first term in \eqref{eq:G_sdc_definition} is the clutter-whitened target-gain matrix. The second term is the penalty induced by the increase in signal-dependent clutter.

\paragraph{Local sensing criterion.}
A Hermitian covariance perturbation $\Delta\mathbf{R}_x$ improves the sensing noncentrality parameter to first order if and only if
\begin{equation}
\operatorname{tr}\!\left(
\mathbf{G}_{\rm sdc}(\mathbf{R}_x)\Delta\mathbf{R}_x
\right)>0.
\label{eq:sdc_perturbation_condition}
\end{equation}
The trace is real for Hermitian perturbations.

\paragraph{Derivative verification.}
Let $\mathbf R\equiv\mathbf R_x$ and $\mathbf V(\mathbf R)\equiv\mathbf R_{\rm IN}(\mathbf R)$. For a Hermitian perturbation $d\mathbf R$, the disturbance perturbation is $d\mathbf V=\mathbf H_I(d\mathbf R)\mathbf H_I^H$, and
\begin{equation}
d\mathbf V^{-1}=-\mathbf V^{-1}(d\mathbf V)\mathbf V^{-1}.
\end{equation}
Differentiating $\Lambda(\mathbf R)=2L\operatorname{tr}(\mathbf V^{-1}\mathbf H_T\mathbf R\mathbf H_T^H)$ gives
\begin{align}
d\Lambda
={}&2L\operatorname{tr}\!\left(
\mathbf V^{-1}\mathbf H_T(d\mathbf R)\mathbf H_T^H
\right)
\nonumber\\
&-2L\operatorname{tr}\!\left(
\mathbf V^{-1}\mathbf H_I(d\mathbf R)\mathbf H_I^H
\mathbf V^{-1}\mathbf H_T\mathbf R\mathbf H_T^H
\right).
\end{align}
Cyclically permuting the trace isolates $d\mathbf R$ and yields \eqref{eq:dLambda}--\eqref{eq:G_sdc_definition}. 

\paragraph{Private-power transfer diagnostic.}
For arbitrary private-power fractions, consider an infinitesimal transfer of private-power fraction from stream \(j\) to stream \(i\), with all beam directions fixed. The induced covariance perturbation is
\begin{equation}
\Delta\mathbf R_x
=
\varepsilon P
\left(
\mathbf w_{p,i}\mathbf w_{p,i}^H
-
\mathbf w_{p,j}\mathbf w_{p,j}^H
\right),
\qquad \varepsilon>0.
\label{eq:private_power_transfer_perturbation}
\end{equation}
By \eqref{eq:dLambda}, this transfer increases the sensing NCP to first order if and only if
\begin{equation}
\mathbf w_{p,i}^H\mathbf G_{\rm sdc}(\mathbf R_x)\mathbf w_{p,i}
-
\mathbf w_{p,j}^H\mathbf G_{\rm sdc}(\mathbf R_x)\mathbf w_{p,j}
>0.
\label{eq:private_power_transfer_sensing_condition}
\end{equation}
The condition identifies sensing-relevant private-power transfers alongside the communication benefits of asymmetric allocation.

\subsection{Derivation of the Three-Dimensional Evaluator}
\label{app:ncp_proof_detail}
Using \eqref{eq:RIN_low_rank}, Woodbury's identity gives
\[
\mathbf R_{\rm IN}^{-1}
=
\mathbf A_p^{-1}
-
\mathbf A_p^{-1}\mathbf U_3\mathbf C_3
(\mathbf I_3+\mathbf M_A\mathbf C_3)^{-1}
\mathbf U_3^H\mathbf A_p^{-1},
\]
which does not require $\mathbf C_3$ to be nonsingular. Substituting this expression and
$\mathbf R_x=\mathbf R_p+\mathbf W_3\mathbf C_3\mathbf W_3^H$
into \eqref{eq:sensing_covariance_ncp_definition}, collecting the direct and low-rank correction terms, and using the definitions in \eqref{eq:3d_aux_definitions} yields \eqref{eq:Lambda_3D}.

\subsection{Proof of Theorem~\ref{thm:sensing_critical_power}}
Substitute
\eqref{eq:sensing_modal_covariances} into \eqref{eq:sensing_block_ncp} to obtain
\begin{equation}
\Lambda_X(P)
=
2P\operatorname{tr}
\left[
(\mathbf R_b+P\mathbf C)^{-1}\mathbf S_X
\right].
\label{eq:exact_ray_trace_form}
\end{equation}
Using
\begin{equation}
(\mathbf R_b+P\mathbf C)^{-1}
=
\mathbf R_b^{-1/2}
\left(
\mathbf I+P\mathbf R_b^{-1/2}\mathbf C\mathbf R_b^{-1/2}
\right)^{-1}
\mathbf R_b^{-1/2}
\end{equation}
and cyclic trace invariance, the eigendecomposition in
\eqref{eq:sensing_clutter_eigendecomposition} gives
\eqref{eq:sensing_modal_block_ncp}; only the diagonal modal target weights in
\eqref{eq:sensing_modal_target_weights} enter the trace. Differentiation yields
\begin{equation}
\frac{d\Lambda_X(P)}{dP}
=
\textcolor{black}{2\sum_i\frac{s_{X,i}}{(1+P\lambda_i)^2}\ge0.}
\end{equation}
Terms with $\lambda_i=0$ grow as $2Ps_{X,i}$, while terms with
$\lambda_i>0$ converge to $2s_{X,i}/\lambda_i$. \textcolor{black}{The derivative is strictly positive exactly when the target return is nonzero. For a finite positive required NCP, continuity and strict monotonicity give a unique finite threshold crossing whenever the limiting NCP exceeds the requirement. Zero-return blocks have zero NCP for all powers and cannot meet a nontrivial detection requirement. In the finite-ceiling case,}
\begin{equation}
\frac{s_{X,i}}{\lambda_i}
-
\frac{Ps_{X,i}}{1+P\lambda_i}
=
\frac{s_{X,i}}{\lambda_i(1+P\lambda_i)}
=
\frac{s_{X,i}}{P\lambda_i^2}
+
o(P^{-1}),
\end{equation}
which gives \eqref{eq:sensing_ceiling_gap}. \textcolor{black}{For a positive finite ceiling, $c_X>0$; evaluating the gap at the unique critical power and letting the required NCP increase to the ceiling gives~\eqref{eq:sensing_critical_power_divergence}.} This proof is exact for the
finite block and does not require
$\mathbf X_0\mathbf X_0^H
=L\mathbf R_x(\theta)$.

For the covariance counterpart, substitute
$\mathbf R_x=P\mathbf R_x(\theta)$ into \eqref{eq:sensing_covariance_ncp_definition}. The same
decomposition applies with
$\mathbf S_X$ replaced by $L\mathbf S_R$, proving
\eqref{eq:sensing_covariance_ncp_modal} and all inherited conclusions. If
$\mathbf X_0\mathbf X_0^H
=L\mathbf R_x(\theta)$, the exact and covariance modal weights coincide
term by term.

{\color{black}
\subsection{Proof of Lemma~\ref{lem:gaussian_sensing_reliability}}
Substituting $\mathbf X(P)=\sqrt P\,\mathbf V_{\mathcal A}\mathbf S_{\mathcal A}$ into~\eqref{eq:sensing_block_ncp} gives $\Lambda_X=2\operatorname{tr}(\mathbf S_{\mathcal A}^H\mathbf G\mathbf S_{\mathcal A})$. Diagonalize $\mathbf G=\mathbf U_G\operatorname{diag}(b_1,\ldots,b_{|\mathcal A|})\mathbf U_G^H$ with unitary $\mathbf U_G$. By unitary invariance, $\mathbf U_G^H\mathbf S_{\mathcal A}$ has independent standard proper complex Gaussian entries. The sum of the squared magnitudes in each row is Gamma distributed with shape $L$ and unit scale, independently across rows. This proves~\eqref{eq:gaussian_block_ncp_distribution}; the moments in~\eqref{eq:gaussian_ncp_moments} follow from independence and $\mathbb E Z_i=\operatorname{Var}(Z_i)=L$.

For the rank, take a compact singular-value decomposition of $\mathbf V_{\mathcal A}$ with rank $d_R$. Its right singular vectors project $\mathbf S_{\mathcal A}$ to a $d_R\times L$ matrix of independent standard proper complex Gaussian entries. Such a matrix has rank $\min\{L,d_R\}$ with probability one, since the set of rank-deficient matrices has Lebesgue measure zero. Multiplication by the full-column-rank left singular-vector matrix and invertible singular-value matrix preserves this rank. Hence $d_X=\min\{L,d_R\}$ with probability one, and~\eqref{eq:sensing_detection_ncp_requirement} yields~\eqref{eq:gaussian_sensing_outage}.
}

\section{Proofs for Joint Feasibility Results}
\label{app:joint_proofs}

\subsection{Proof of Theorem~\ref{thm:joint_criticality}}
Fix $\mathbf r_{\mathrm{str}}$ and mode $m$. If
$\Xi_m(\mathbf r_{\mathrm{str}})>1-\epsilon_s$, the definition of the supremum
implies that some $\theta\in\mathcal D_m^{\mathrm{comm}}(\mathbf r_{\mathrm{str}})$ satisfies
$p_{{\rm out},\infty}^{\rm sen}(\theta)<\epsilon_s$. Corollary~\ref{cor:sensing_outage_floor} then gives
$P_{{\rm crit},{\rm out}}^{\rm sen}(\theta;\epsilon_s)<\infty$,
and Corollary~\ref{cor:fixed_design_joint_power} gives finite joint critical
power. This proves \eqref{eq:joint_family_strict_feasibility}.

If $\Xi_m(\mathbf r_{\mathrm{str}})<1-\epsilon_s$, every communication-feasible
design has $p_{{\rm out},\infty}^{\rm sen}>\epsilon_s$ and therefore infinite
sensing critical power by Corollary~\ref{cor:sensing_outage_floor}. Designs
outside $\mathcal D_m^{\mathrm{comm}}(\mathbf r_{\mathrm{str}})$ already have infinite communication
critical power. Hence every mode-$m$ design has infinite joint critical
power, proving \eqref{eq:joint_family_strict_feasibility}. If
$\Xi_m=1-\epsilon_s$, a finite joint critical power can only occur for a
communication-feasible design with sensing floor exactly $\epsilon_s$; the
remaining necessary and sufficient condition is precisely
\eqref{eq:sensing_floor_equality_boundary}. The total-rate statements
follow after optimizing over the admissible positive-common-rate splits.
Finally, \eqref{eq:joint_structural_necessity_exact} is the definition of
\textcolor{black}{structural necessity} expressed through the two mode-level
critical powers. When neither $\Xi_m^+$ lies on the equality boundary, the
strict-side results give \eqref{eq:joint_structural_necessity_strict}.

\subsection{Proof of Corollary~\ref{cor:budget_structural_necessity}}
Equation~\eqref{eq:joint_budget_feasible_set} contains exactly the
mode-$m$ designs, over the admissible positive-common-rate splits, that meet
both operational outage requirements under $P_{\max}$. The set criterion
\eqref{eq:joint_budget_necessity_exact} follows directly. When the
relevant mode minima are attained, it is equivalent to
\eqref{eq:joint_budget_necessity_threshold}.

\subsection{Proof of Proposition~\ref{prop:structural_certificate}}
For an admissible mode-C design, define
\begin{equation}
\mathbf S_{\rm C}
\triangleq
\mathbf H_T\mathbf R_x(\theta)\mathbf H_T^H,
\qquad
\mathbf C_{\rm C}
\triangleq
\mathbf H_I\mathbf R_x(\theta)\mathbf H_I^H.
\label{eq:common_certificate_sum}
\end{equation}
Under \eqref{eq:joint_mode_c_covariance_dominance},
$\mathbf S_{\rm C}\preceq\kappa_{\rm C}\mathbf C_{\rm C}$, so
$\operatorname{range}(\mathbf S_{\rm C})\subseteq
\operatorname{range}(\mathbf C_{\rm C})$ and \textcolor{black}{no corresponding normalized waveform block can}
create target energy outside the aggregate clutter-response span. Hence
$\Lambda_{X,\infty}<\infty$ almost surely. With
$\mathbf R_b=\sigma_r^2\mathbf R_0$, let
\begin{equation}
\widetilde{\mathbf C}_{\rm C}
=\mathbf R_b^{-1/2}\mathbf C_{\rm C}\mathbf R_b^{-1/2},
\qquad
\widetilde{\mathbf S}_{\rm C}
=\mathbf R_b^{-1/2}\mathbf S_{\rm C}\mathbf R_b^{-1/2}.
\label{eq:common_certificate_whitened}
\end{equation}
The covariance ceiling satisfies
\begin{align}
\Lambda_{\infty}(\theta)
&=
2L\operatorname{tr}\!\left(
\widetilde{\mathbf C}_{\rm C}^{\dagger}
\widetilde{\mathbf S}_{\rm C}
\right)
\nonumber\\
&\le
2L\kappa_{\rm C}\operatorname{rank}(\mathbf C_{\rm C})
\le
2L\kappa_{\rm C}\textcolor{black}{d_{I,C}^{\max}}.
\label{eq:common_certificate_ceiling_bound}
\end{align}
For every finite $P$, Proposition~\ref{prop:sensing_covariance_mean_ncp} gives
$\mathbb E_{\mathbf S_{\mathcal A}}[\Lambda_X(P)\mid\theta]
=\Lambda(P,\theta)$. Since $\Lambda_X(P)$ increases
pointwise to the finite $\Lambda_{X,\infty}$, monotone convergence yields
\begin{equation}
\mathbb E_{\mathbf S_{\mathcal A}}[\Lambda_{X,\infty}\mid\theta]
=\Lambda_{\infty}(\theta).
\label{eq:mean_high_power_block_ncp}
\end{equation}
Therefore
\begin{align}
1-p_{{\rm out},\infty}^{\rm sen}(\theta)
&=
\Pr\{\Lambda_{X,\infty}>\Lambda_{\min}(d_X)\mid\theta\}
\nonumber\\
&\le
\Pr\{\Lambda_{X,\infty}>\textcolor{black}{\Lambda_{\mathrm{lo}}}\mid\theta\}
\nonumber\\
&\le
\frac{\Lambda_{\infty}(\theta)}
{\textcolor{black}{\Lambda_{\mathrm{lo}}}}
<1-\epsilon_s,
\label{eq:modeC_markov_reliability_bound}
\end{align}
where the second inequality is Markov's inequality and the last uses
\eqref{eq:joint_mode_c_reliability_certificate}. Thus every mode-C design
has $p_{{\rm out},\infty}^{\rm sen}>\epsilon_s$ and infinite sensing critical
power, proving \eqref{eq:joint_mode_c_infeasibility_certificate}.

A convenient beamwise sufficient test for
\eqref{eq:joint_mode_c_covariance_dominance} is unchanged: if every beam
$\mathbf w$ that can carry positive power in Mode C satisfies
\begin{equation}
\mathbf H_T\mathbf w\mathbf w^H\mathbf H_T^H
\preceq
\kappa_{\rm C}
\mathbf H_I\mathbf w\mathbf w^H\mathbf H_I^H,
\label{eq:generator_clutter_dominance}
\end{equation}
then summing these inequalities with the nonnegative stream-power fractions
gives \eqref{eq:joint_mode_c_covariance_dominance}.

For the hybrid design, let
$\mathbf P_{\perp I}\triangleq
\mathbf\Pi_{\ker[(\mathbf H_I\mathbf W_{\mathcal A,{\rm H}})^H]}$.
Condition~\eqref{eq:joint_hybrid_clutter_null_direction} gives
$\mathbf P_{\perp I}\mathbf H_T\mathbf w_r\neq\mathbf0$, while
$\mathbf P_{\perp I}\mathbf H_I\mathbf W_{\mathcal A,{\rm H}}=\mathbf0$.
Under \eqref{eq:joint_hybrid_nondegenerate_block}, the realized target block
therefore has nonzero energy in a clutter-null receive direction almost
surely. Theorem~\ref{thm:sensing_critical_power} then gives
$\Lambda_{X,\infty}=+\infty$ almost surely and hence
$p_{{\rm out},\infty}^{\rm sen}=0$. The assumed communication-feasible
hybrid design has finite communication critical power, so Corollaries~\ref{cor:sensing_outage_floor} and~\ref{cor:fixed_design_joint_power} give
$P_{{\rm H},{\rm rel}}^{\star,+}<\infty$. Together with the mode-C result,
the dedicated sensing stream is \textcolor{black}{structurally necessary}.
For independent absolutely continuous active symbols,
\eqref{eq:joint_hybrid_clutter_null_direction} makes the projected symbol
combination nondegenerate, so \eqref{eq:joint_hybrid_nondegenerate_block}
holds with probability one.

\bibliographystyle{IEEEtran}
\bibliography{references}

\end{document}